%% file: main.tex
\documentclass[a4paper,fleqn]{cas-dc}

\usepackage[numbers,sort&compress]{natbib}
\usepackage[T1]{fontenc}
\usepackage{amsmath,amssymb}
\usepackage{booktabs}
\usepackage{array}
\usepackage{tabularx}
\usepackage{longtable}
\usepackage{multirow}

\definecolor{tcnblue}{HTML}{0065BD}
\newcommand{\state}[1]{\textit{#1}}
\newcommand{\tcnstyle}[1]{\textcolor{tcnblue}{\textsf{\footnotesize TCN-#1}}}
\newcommand{\tcn}[1]{\hyperref[req:tcn#1]{\tcnstyle{#1}}}
\newcommand{\tcnanchor}[1]{\phantomsection\label{req:tcn#1}\tcnstyle{#1}}

\makeatletter
\def\@dbflt#1{\@ifnextchar[{\@xdblfloat{#1}}{\edef\reserved@b{\noexpand\@xdblfloat{#1}[\csname fps@#1\endcsname]}\reserved@b}}
\makeatother
\ExplSyntaxOn
\cs_set:Npn \__first_footerline:
  { \group_begin: \small \sffamily \__short_authors: :~ { \rmfamily \itshape Preprint } \group_end: }
\ExplSyntaxOff

\begin{document}

\shorttitle{TC-Next: Implement Profiles}
\shortauthors{T. Oksanen and H. Auernhammer}

\title [mode = title]{TC-Next: Implement Profiles for a Plug-and-Play ISO 11783 Task Controller}

\author[1,2,4]{Timo Oksanen}\cormark[1]
\author[1,3]{Hermann Auernhammer}

\affiliation[1]{organization={Chair of Agrimechatronics, Technical University of Munich (TUM)}, country={Germany}}
\affiliation[2]{organization={Munich Institute of Robotics and Machine Intelligence (MIRMI), Technical University of Munich (TUM)}, country={Germany}}
\affiliation[3]{organization={Senior Excellence Faculty, Technical University of Munich (TUM)}, country={Germany}}
\affiliation[4]{organization={Aalto University, Department of Electrical Engineering and Automation}, country={Finland}}

\cortext[1]{Corresponding author: timo.oksanen@tum.de}

\begin{abstract}
The Task Controller (TC) of ISO 11783 is used worldwide for prescription maps, section control and documentation, but implements and TCs of different makes still need plugfests, bilateral tests and copied device descriptions to work together. The cause is architectural, because the device descriptor object pool (DDOP) is free in structure and content, and the conformance test cannot check either. An open dictionary was chosen for maintainability in 1993, typing was removed around 2003 and specification by example followed in 2015; therefore, detail fixes cannot converge. Autonomous machines remove the operator who compensates today, which turns incompatibility into a safety and liability risk. The proposed TC-Next types the device description with one Base profile, flat Implement profiles and reusable building blocks, where presence is deterministic as mandatory, conditional, all or none or forbidden, only listed data items are allowed and every required value is sent explicitly. A twin-rate disc fertilizer spreader is specified as a complete, machine-readable Implement profile; legacy rules accept several structures, whereas the profile admits exactly one, and the DDOP validation can be generated from the same file. The changes cover a version handshake with a legacy branch, a new normative annex that replaces the example-based Annex F, a maintenance agency and profile-based conformance tests. This should have been done at the foundation, but it is not too late because the market still runs version 3. Ending the standstill needs this technical step and leadership in the organization that carries the delegated standardization work.
\end{abstract}

\begin{keywords}
ISOBUS \sep device profiles \sep interoperability \sep conformance testing \sep autonomy
\end{keywords}

\maketitle

\section{Introduction}
\label{sec:1}
\subsection{Task control in ISO 11783: a success with a compatibility tax}
\label{sec:1.1}
ISO 11783, which is commonly marketed as ISOBUS, defines the open tractor-implement network~\cite{Oksanen.2021,ISO11783-10}. Within this network, the Task Controller (TC) part of this standard executes tasks that are planned in the farm management information system (FMIS), which include prescription maps, section control, and documentation~\cite{Oksanen.2021,ISO11783-10}. Historically, the TC started as variable-rate control of a fertilizer spreader and a mounted sprayer, and grew in many directions~\cite{Auernhammer.1996,Oksanen.2021}, among them the return of executed work to the FMIS on memory cards. ISO 11783 decisively advanced interoperability in agriculture~\cite{Doerr.2023}; the aim of this standard is plug-and-play across brands, so that any implement works with any tractor and terminal~\cite{Brodie.2023}. Plug-and-play has been the core requirement of ISO 11783 since its birth, and the LBS requirements of 1989 already asked for connecting implements from different companies without problems~\cite{Auernhammer.1989}. This requirement is apparent on several layers of the OSI model, for example through an automatic terminating bias circuit on the physical layer, CAN frame arbitration, dynamic addressing~\cite{Stone.1999}, and the client-server model with the discovery of servers by their status messages. However, the implement describes itself to the TC on the data level without typing, which means every TC must interpret each description anew, and this missing typing is the gap that this paper addresses.

\begin{figure}[pos=b]
   \centering
   \includegraphics[width=\columnwidth]{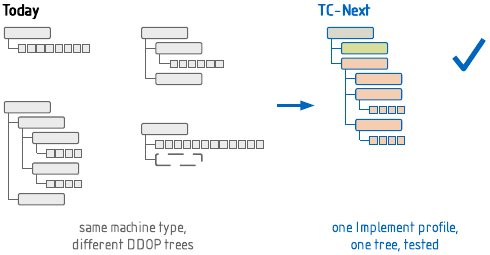}
   \caption{Today, implements of the same type are described by different DDOP structures; with TC-Next, an Implement
   profile admits exactly one structure, which the conformance test checks.}
   \label{fig:graphical}
\end{figure}

However, interoperability in digital farming is still not sufficient~\cite{Doerr.2023}, and multi-brand interconnectivity is named the biggest challenge~\cite{Mago.2021}. Similar implements have vastly different device descriptions, and compatibility is unknown until two products meet~\cite{Siponen.2022} (Fig.~\ref{fig:graphical}). Since implements and TCs come from many manufacturers, not all combinations can be tested before sale. Therefore, in practice, plugfests and bilateral tests are used to find incompatibilities, and newcomers copy device descriptions of their competitors to be on the safe side. The cost of this practice is borne by newcomers, by TC makers who face N times M combinations of implements and TCs, and finally by farmers. Together, the authors have worked on the TC protocol development since 1989 in standardization, industry project teams, and plugfests, and this paper collects that experience into a proposal for the next TC generation.
\subsection{Future requirements}
\label{sec:1.2}
Today, the operator notices a mismatch and works around it, which includes switching sections by hand or correcting the rate; the operator also ignores a wrong coverage map and finishes the work manually. However, autonomous traction units pull existing implements in the traditional manner~\cite{Edet.2020}, whereas no operator sits in the cab to compensate for a mismatch in autonomous operation. Humans who supervise such operation remotely then have minimal knowledge of the status of the machine~\cite{Shutske.2023}. Machine-readable, reliable states and data from the implement are thus a precondition for autonomous operation and no longer a convenience.

Standards make interoperability of components from different companies possible~\cite{Shutske.2025}, and in product liability, defects are judged against the state of the art~\cite{Basu.2020}. As a result, poor TC compatibility turns from a cost into a safety and liability risk once the operator is no longer in the loop. Nevertheless, the timing for a correction is favourable, as the market still runs version 3 of the TC, and version 4 was never adopted for conformance testing. A clean next version is therefore still possible, because no installed base of a newer version exists.
\subsection{Contributions and structure}
\label{sec:1.3}
The TC should have been strongly typed from the beginning with device profiles, as in industrial automation with CANopen or DeviceNet~\cite{Oksanen.2021}. This paper makes the idea operational for the next version of ISO 11783-10, which is called TC-Next in this paper as a proposal. Throughout the paper, the mechanism carries the argument, while the example content is illustrative and is to be finalized by the profile project teams.

This paper addresses four research questions. First, RQ1 asks why TC interoperability has remained unsolved despite certification, which is answered in Sections~\ref{sec:3} and~\ref{sec:4}. Second, RQ2 investigates which design principles remove the freedom of structure and content of the device description, and Section~\ref{sec:5} provides the answer. Third, RQ3 asks whether these principles can be specified as a machine-readable, testable Implement profile for a real implement type and checked automatically, as discussed in Sections~\ref{sec:6} and~\ref{sec:7}. Finally, RQ4 asks which changes to the standard, to the governance of the data dictionary and to the conformance test this requires, which is addressed in Sections~\ref{sec:6} and~\ref{sec:7}.

This work provides five contributions: first, a problem analysis with evidence from standards, the dictionary, and observations from practice. Second, we propose design principles for strict Implement profiles. Third, the TC-Next architecture is described, which contains a Base profile, Implement profiles, a version handshake, and changes to ISO 11783-10, ISO 11783-11, and the conformance test. Fourth, a worked profile for a twin-rate disc fertilizer spreader is presented in detail, and a catalogue of further profiles is also included. Fifth, the governance is addressed, where project teams of experts develop new profiles and a proposed Implement Profile Maintenance Agency (IPMA) with subgroups maintains the published profiles, replacing today's maintenance agency of the data dictionary.

Both authors took part directly in many events of Section~\ref{sec:3} and in the observations of Section~\ref{sec:4}. Where no cited source exists, statements rest on the authors' meeting notes, committee participation and direct experience, which the reader should take as first-hand evidence, not as documented sources.

\section{Background: a primer}
\label{sec:2}
\subsection{Task controller and device description}
\label{sec:2.1}
In a typical workflow, the FMIS plans a task and the TC executes it~\cite{ISO11783-10,Oksanen.2021}, where the TC is a function of its own, although it often runs in the same hardware as the terminal. In turn, the implement electronic control unit acts as a TC client, where the TC sends setpoints, logs actual values and switches sections~\cite{ISO11783-10,Oksanen.2021}. The implement describes itself to the TC by a device descriptor object pool (DDOP), which is uploaded at connection. The DDOP contains a device object (DVC) that identifies the implement via NAME, software version, serial number, structure label, and localization label~\cite{ISO11783-10}. The pool further includes device elements (DET), device process data (DPD) as a variable, device property (DPT) as a constant, and device value presentation (DVP) for display scaling and unit~\cite{ISO11783-10}.

Device element types include device, function, bin, section, unit, connector, and navigation reference, and these elements form a tree via parent references, which is illustrated in Fig.~\ref{fig:profile} in Section~\ref{sec:7.1}. Two identifiers exist per element, where the element number addresses process data on the bus and the object ID references the element within the pool. Every DPD and DPT carries a data dictionary identifier (DDI) that points to an entry of the ISO 11783-11 dictionary. DPD properties include membership of the default logging set and the ability to be set by the TC, and the triggers that define when a DPD value is sent are time interval, distance interval, threshold, on change, and total.

The same object model is used in two serializations, which are ISO-XML for FMIS task data and a binary pool over CAN. Before the pool upload, the TC and the client exchange the supported version via a version message. In practice, the market today runs version 3, whereas version 4 was specified in the 2015 edition but not adopted in the field due to a missing conformance test. Finally, additional AEF functionalities are provided on top, which include TC-BAS for totals, TC-GEO for position-based control and prescription maps, and TC-SC for section control~\cite{Oksanen.2021}.
\subsection{The data dictionary and its governance}
\label{sec:2.2}
ISO 11783-11 today is an online database at isobus.net, and the published part points to it~\cite{ISO11783-11,ISO11783-11.2007}. A data dictionary entity (DDE) consists of one DDI plus definition, unit, resolution, range, comment, and status. In September 2026, the database contained 776 entities, where the first 122 entities are originals from 2003. Growth is request-driven, and any registered requester may submit a request, while a maintenance group of industry experts decides per request. Peaks of 129 new entities occurred in 2015 and 80 in 2019, and five companies have submitted 64 \% of all entities, which shows a strong concentration of contributors.

Device classes appear only as descriptive tags. For example, 47 \% of all entities are tagged as used by class 5 (Fertilizer), but none is tagged for class 5 only. Therefore, these tags do not narrow the choice of DDIs for a given implement type. In addition, PDF supplements to single entities are provided as attachments, and these attachments carry modelling rules in normative-looking language, such as the attachment for DDI 158~\cite{ISO11783-11.ATT158} and the one for single and multiple product implements~\cite{ISO11783-11.ATT178}. However, only a few entities say on which element they must appear, and none says in which implement type. 
\subsection{Conformance testing and plugfests}
\label{sec:2.3}
A complex communication standard always leaves room for interpretation, whereas a mechanical interface is checked with a caliper~\cite{Oksanen.2021}; communication standards are checked only with special tools~\cite{Oksanen.2021}. Therefore, the AEF, which was founded in 2008 by seven manufacturers and two associations, runs the conformance test at recognized test labs, publishes certified products in a database, and holds plugfests twice a year~\cite{Olliver.2023}. Within this framework, guidelines and exceptions act as fast patches to ISO 11783~\cite{Oksanen.2021}. In particular, the UT (universal terminal) serves as a positive reference, because it uses an extended conformance test~\cite{Oksanen.2021}. As a result, field issues were reduced remarkably, and practical UT compatibility was rather good by 2020~\cite{Oksanen.2021}. The first editions of Part 6 defined optional object types and free parameters, such as the number of soft keys, resolution, and colours~\cite{Oksanen.2021}. Every implement had to adapt to each terminal, and the standard moves towards a fixed set of mandatory elements where optional object types fade out~\cite{Oksanen.2021}.

However, current TC testing is a check of protocol behaviour and a device description check of about 30 rules. This process verifies formal integrity and the presence of functionality items, such as section control and prescription control variables and basic geometry. Content is checked only for a configured short list of rate DDI pairs, and no implement type is verified, so no test checks whether the description fits the machine. As a consequence, a TC server and a TC client can both pass these tests and still fail together in the field~\cite{Oksanen.2021}. Therefore, plugfests and bilateral tests fill the gap. Plugfests represent the first, simple, and very successful answer to multi-brand interoperability, where manufacturers meet, connect their prototypes and products, and fix mismatches together. In addition, the first ISO 11783 plugfest took place in Wageningen in 2001~\cite{Oksanen.2026b}. These events are useful for newcomers and for revealing loopholes, but their results have no official value~\cite{Oksanen.2021}.
\subsection{Device profiles in other industries}
\label{sec:2.4}
Industrial automation types its devices through a fixed object model per device type with mandatory, optional and manufacturer-specific items~\cite{Goessling.2014}, an approach that is used in CANopen device descriptions, PROFIBUS PA, and GSD~\cite{Goessling.2014}. Such profiles aim at devices of one class that system designers and integrators can handle without special tool configuration~\cite{Goessling.2014}, although the manufacturer-specific area leaves room for extensions~\cite{Goessling.2014}. In the process industry, NAMUR uses a core idea that 20 to 25 standard parameters with fixed names suffice for the fast commissioning of the basic functions of a field device~\cite{Brucker.2016}. In contrast, earlier transducer profiles gained little acceptance because they were not binding and did not separate standard items from vendor extras~\cite{Brucker.2016}. In device integration, an information model acts as a contract, which consists of a fixed base type and a layered domain model~\cite{Grossmann.2016}. In this way, one device package is used for all tools~\cite{Grossmann.2016}. Similarly, OPC UA uses agreed type definitions with inheritance and a fallback to the supertype~\cite{Profanter.2021}. However, this approach assumes that manufacturers agree on common type definitions~\cite{Profanter.2021}.

Likewise, plug-and-produce in manufacturing is enabled by a standardized, machine-readable self-description~\cite{Khabbazi.2024}. Nevertheless, a lesson from energy automation, IEC 61850, shows that options, generic nodes and vendor dialects impair interoperability despite a standard model~\cite{Keppler.2026}. Vendor extensions are also missed by formal tests~\cite{Keppler.2026}. Therefore, in our view, the options in the profile must be closed to solve this problem. Consumer electronics follows the same pattern, where the Bluetooth Heart Rate Profile defines a sensor role and a collector role, marks each item as mandatory, optional or conditional, and verifies the claimed support in a qualification program~\cite{Bluetooth.HRP}, so that collectors and sensors of different makes interoperate. Across these industries, a common pattern of success exists, which includes a narrow scope, a fixed template, a profile-specific test, and a community that demands it. In contrast, ISO 11783 task control today has no profile identifier and no per-type mandatory set, and proprietary DDIs are used without rules.

\section{How the freedom arose: a short history}
\label{sec:3}
\subsection{LBS: typed identifiers and an open dictionary (1987 to 1993)}
\label{sec:3.1}
The concept of a universal serial data link for farm machinery came from the German Federal Research Centre of Agriculture (FAL) in the early 1980s and was first published in English in 1984~\cite{Jahns.1984,Speckmann.1999}. It followed an earlier, unsuccessful attempt to standardize communication in livestock buildings. The 1984 concept already proposed different addresses for each type of implement, such as sprayers and ploughs, a scheme that needed the agreement of all producers, and it stated that ``the more restrictive the standardization ... is, the less expensive the hard- and software''~\cite{Jahns.1984}. In the same period, a proposal from the United States asked for a specification ``restrictive enough to ensure compatibility between all qualifying systems'' and noted that such a standard would need a champion in the market~\cite{Searcy.1986}. An industry working group followed in 1986 and an ad hoc group in 1987, whose work led to DIN 9684~\cite{Speckmann.1999}.

ISO 11783 grew out of the German agricultural bus system LBS (DIN 9684 Parts 2 to 5). The LBS requirements of 1989 demanded central operation of all implement electronics from the driver's seat and the problem-free connection of machines and implements from different companies~\cite{Auernhammer.1989}. In addition, these requirements specified control functions from the farm computer to the implement and process data back to the farm computer, which defined the later role of the TC. In today's words, this was a requirement for multi-brand plug-and-play, although the document was written before the term plug-and-play became common. In LBS, most data identifiers carried a 4-bit implement type, which allowed for 16 implement classes~\cite{Auernhammer.1989}. A data dictionary standard was demanded in 1993 for comparable data, and the TC was named as a future bus participant~\cite{Auernhammer.1993}. It was also argued that a list of data elements was not sufficient in 1993, so an information model was needed~\cite{Goense.1993}. In the development of LBS two worlds met: experienced assembler programmers who packed information into few bits for microcontrollers with little memory, and participants of the ESPRIT project Computer Integrated Agriculture from 1990 to 1991~\cite{ESPRIT.CIA}, who brought a background in farm management systems and information modelling. In addition, both worlds are still visible in ISO 11783, where the relationship diagram of Part 10 reflects the information modelling and the DDEs of Part 11 reflect the compact bit-oriented identifiers. In addition, an independent test centre was proposed to detect false or varying standard interpretations in 1993~\cite{Speckmann.1993}.

The identifiers and their content remained an intensive topic over many consecutive meetings, which began with the establishment of the working group ``Identifier'' in May 1988. This group produced its report, known as the Robra list, in October 1988, and conducted further discussions throughout 1989~\cite{Oksanen.2021}. The scheme organized process data in a 16 by 16 matrix, where the data was divided into 16 value groups of 16 instances each~\cite{Robra.1993}. Some rows had a fixed meaning, and part of the fields remained fixed across all implement classes, while the sprayer served as an example for filling the matrix~\cite{Robra.1993}. Together with the 16 implement classes, this approach created 16 lists, one per class, which formed a first comprehensive, typed system. Universal mobile process computers for implements were already available on the market from 1987~\cite{Oksanen.2021}. In the first LBS meetings, the basics of one of these process computers were discussed intensively as a candidate for the standard. However, the field-proven data handling of these systems was not taken over into the scheme. Members criticized the scheme as far too extensive, since many items were not needed or were required only much later. As a result, the group reduced the identifiers to minimum requirements in March 1989~\cite{Oksanen.2021}, and the published lists became strongly simplified. A unique chance was lost to build on implement-specific lists and to secure interoperability in LBS. In addition, classes of data are not a device structure, as a class provides only a namespace for data. This namespace states neither which elements an implement has, nor how they relate, nor which data are mandatory per implement type. For example, a slurry tanker and a fertilizer spreader shared the implement class fertilizing in the pilot project, which meant their combination needed different mounting positions~\cite{Schloesser.1994}.

The LBS group worked under time pressure, which became evident in January 1989 when the German farm machinery industry association asked for speedy further processing~\cite{Oksanen.2021}. In addition, industry members repeatedly pressed for a fast standard and for its fast transfer to ISO. The tractor-internal bus was not part of the standard, and any device on the bus was called an implement~\cite{Oksanen.2021}. In the LBS discussions, the group could take no position on tractor data beyond the base values of the signal socket; therefore, LBS defined no data model of the tractor. DIN 9684-1 made the tractor the signal source, while the 1984 concept already linked the mobile system to the farm computer by ``intelligent credit cards'', that is, chip cards~\cite{Jahns.1984}.

The pressure originated from the fact that manufacturers were still deciding internally which technology their own vehicle buses would use after LBS had chosen CAN, considering CAN or other automotive-derived buses. For example, at least one manufacturer already used a network based on CCD, an automotive serial bus, on its equipment~\cite{Stone.1999}. These internal decisions were reflected in LBS, where some manufacturers wanted the implement bus and their internal bus to be the same technology. These manufacturers pressed for a fast finalization of LBS, which would also make CAN their internal standard. Eventually, all tractor manufacturers moved to CAN, although some did so sooner and some later. By the mid-2000s, two tractor-internal CAN segments plus one for ISO 11783 were the typical architecture~\cite{Oksanen.2026b}. Decisions on the LBS data model were taken under a schedule that interests outside the data model had set.

Sprayers and fertilizer spreaders were the first mechatronic implements, which used electro-hydraulic or direct electric valves. Other implements, for example seeders and planters, would follow when their manufacturers reached them in their own development, independent of LBS. Due to the time pressure, LBS restricted its work to the distribution of fertilizer and plant protection products, which are still the central tasks of digital process control in field farming. In addition, few suppliers of implement electronics existed at the time. Universal mobile process computers for implements were available from 1987, and two of them together sold more than 100000 units~\cite{Oksanen.2021}. Most makers of distribution implements used one of two supplier systems; therefore, type-specific task control standards seemed unnecessary at the time. However, many manufacturers exist today, and the dictionary contains 776 entities~\cite{ISO11783-11}, which means that the need for strict Implement profiles grows with the number of manufacturers. Early in the LBS work, the group was introduced to an industrial CAN application layer that later became CANopen. The presentation concerned the communication profile, which is a different layer from device profiles, and it came before CANopen defined its device profiles. The group decided to remain separate, and only sporadic contacts occurred afterwards. LBS and CANopen developed separately, and LBS did not take up the device profiles that CANopen defined later.

However, the decisive choice in 1993 was that a fixed process data dictionary with a maintenance committee was judged impossible~\cite{Robra.1993}. Instead, the scheme was kept open so that supplements could be added at any time and by any expert~\cite{Robra.1993}. This choice was made for good reasons of maintainability, and it is the root of today's content freedom. In 1994, a pilot project concluded that task and FMIS data transfer were the largest gaps, which could not be tested~\cite{Schloesser.1994}. According to the designers, function descriptions give manufacturers room for their own profile, but they yield interpretable texts that result in incompatibility~\cite{Schloesser.1994}. An early TC application, in 1995, was an LBS terminal with an integrated TC and a fertilizer spreader with site-specific setpoints~\cite{Auernhammer.1996}.
\subsection{LBS: pilot, first plugfest and early dialects (1990 to 2001)}
\label{sec:3.2}
The pilot project from 1990 to 1993 worked as learning by doing and focused again only on distribution implements. This project used prototypes of a fertilizer spreader, a slurry tanker, and a sprayer, which were combined with two tractor groups~\cite{Schloesser.1994}. These prototypes were built in parallel with the standard, so non-functional or incomplete requirements were not fixed in the standard~\cite{Schloesser.1994}. In addition, a test system of the DLG test centre analysed the bus traffic~\cite{Speckmann.1993}. This system tested the physical layer and performed trace analysis of CAN, system management and messages, virtual terminal, and job processing, which allowed the detection of incorrect or missing data and false reactions~\cite{Speckmann.1993}. These test methods stayed available for the manufacturers' own pre-testing~\cite{Schloesser.1994}. Although a conformance tester and a reference terminal were built for LBS, a complete verification of an implementation was still judged impossible~\cite{Speckmann.1999}. The pilot ended with the first LBS plugfest in Groß-Umstadt in 1993~\cite{Oksanen.2026b}. Here, the participants connected two fertilizer spreader combinations at the front and rear sockets required by the bus definition, and the second combination appeared on the display of the first. Four manufacturers had implemented LBS so that it worked as plug-and-play. In the PC industry, the first plug-and-play specification for expansion cards reached release 1.0 in May 1993, which enabled automatic configuration without user intervention~\cite{Intel.1994}. However, plug-and-play reached everyday use only with USB from 1996, where devices of one class share a single class driver, for example keyboards and mice that work without a separate driver installation~\cite{USB.HID}. Multi-brand plug-and-play worked in agriculture in 1993, the same year as the first specification of the PC industry and three years before USB.

LBS started at 50 kbaud~\cite{Oksanen.2026b}, while the ISO group had meanwhile chosen 125 kbaud. In December 1997, LBS formally adopted 125 kbaud in its DIN draft~\cite{Oksanen.2021}, which was decided at one of its last meetings against a test report that had questioned the transfer rate. As a result, both systems could share one bus, which allowed a safe migration from LBS to ISO. However, ISO then raised its rate to 250 kbaud, harmonized with SAE J1939~\cite{Oksanen.2026b}. This change made ISO independent of LBS and fast to the market, so the shared bus was not used as a migration path. The history shows both options for a transition, namely a bridge between the old and the new system and a clean break. TC-Next uses both strategies, applying a clean break in the data model and a legacy branch for the installed base (Section~\ref{sec:6.1}).

By 2001, however, compatibility problems were observed from more than 130 pages of standard, where interpretation occurred according to judgement or experience and no neutral test station existed~\cite{Spangler.2001}. These problems were stated to apply in the same way for ISO 11783~\cite{Spangler.2001}, and each manufacturer built an individual and incompatible implementation~\cite{Spangler.2001b}. Already earlier, a simulation study of DIN 9684 showed that two vendors following the standard could block each other because the standard did not specify which message priority to use~\cite{Hofstee.1997}. In fact, two incompatible dialects were built by the first four companies, which were merged into LBS+ in 2000~\cite{Spangler.2001c}. Therefore, it was recommended to clarify DIN 9684 before its integration into ISO 11783~\cite{Spangler.2001c}. In the end, LBS uptake in practice remained very reserved, among other reasons due to incompatibilities, insufficient definition of the TC, missing test facilities and certification~\cite{Auernhammer.2006}. Thus, the problem and its remedies, such as an information model and a test centre, were already known at the foundation of ISO 11783.
\subsection{ISO 11783: flat dictionary and generic device description (1999 to 2005)}
\label{sec:3.3}
The ISO dictionary inherited elements from the LBS standard DIN 9684~\cite{Auernhammer.2006}. ISO 11783 took its basic communication structure from SAE J1939 and its applications largely from DIN 9684~\cite{Stone.1999}; for example, the task controller part came from the DIN 9684 interface to the management computer. The 1999 working draft of Part 11 inherited the typed scheme of LBS, where data elements were typed per implement class across 16 classes, each forming a 16 by 16 matrix. DIN 9684-3 of 1997 used a process data identifier that carried the implement type and a data-object matrix of columns and rows~\cite{Speckmann.1999}. The ISO process data message of 1999 used an implement-type field and its data dictionary field to identify the variable as a function of the implement type~\cite{Stone.1999}. These matrices acted as namespaces, and nothing was mandatory per class. However, from 2001 to 2002, the implement type was removed from the process data identifier, and the dictionary was turned into a flat linear list, now known as DDEs. This change occurred because the grouped matrix was hard to expand and maintain, and the schedule demanded running systems.

In 2003, the committee draft with the ADIS (Agricultural Data Interchange Syntax) failed its vote. Instead, an XML interface for task data was adopted in 2003, and the DDE was defined as one identifier plus its definition. By 2005, a generic device description existed, which made no difference between an implement, a sensor system or a tractor. In this description, the hierarchy was optional and the method to describe a given machine with DDEs was left open. In 2005, Part 10 used XML with implement configuration data for the product delivery elements, such as nozzles and row units, while Part 11 gave one data identifier per data element~\cite{Benneweis.2005}. The implementation groups defined Implementation Levels up to level 4~\cite{Oksanen.2021}, which fixed version combinations, a mandatory minimum subset of Part 10 ISO-XML objects, and element limits. This early step aimed to close options in the task data, although the device description itself remained untyped. A later review expected ISO implementations to reach only a minimum level of compatibility~\cite{Auernhammer.2006}. The reference information model behind the task data was meant to be descriptive and not prescriptive, which allowed alternative methods~\cite{Goense.1996}. In retrospect, each step had a good reason, including maintainability, schedule, and generality, but together they removed typing from the data model. The design was also a balancing act, where experts with an academic background aimed at covering every imaginable implement, whereas product developers had to make it run on ECUs and terminals with limited memory and processing power, pass validation, and keep the added cost of equipment and terminals economic. A typed plug-and-play model was known not only in industrial automation (Section~\ref{sec:2.4}) but was also everyday practice in the PC market when ISO 11783 removed typing from 2001 to 2003. Therefore, profiles should have entered the design here, about 2003, before market adoption made changes expensive.
\begin{table*}[pos=t]
\centering
\caption{Milestones of task control data modelling, 1984 to 2026.}
\label{tab:timeline}
\small
\renewcommand{\arraystretch}{1.08}
\setlength{\tabcolsep}{5pt}
\begin{tabular}{@{}l >{\raggedright\arraybackslash}p{0.24\textwidth} >{\raggedright\arraybackslash}p{0.3\textwidth} >{\raggedright\arraybackslash}p{0.3\textwidth}@{}}
\toprule
\textbf{Year} & \textbf{Milestone} & \textbf{Decision} & \textbf{Consequence}\\
\midrule
1984 & Concept of standardized data transfer \cite{Jahns.1984} & Serial bus with an address per implement type, e.g.\ sprayers and ploughs; restrictive standardization judged cheaper. & Typing of implements proposed before the standard work started.\\
\addlinespace[1pt]
1989 & LBS requirements \cite{Auernhammer.1989} & Implement type coded in the data identifiers; connection of implements from different companies without problems. & Data typed by implement class from the start; plug-and-play required before the term was common.\\
\addlinespace[1pt]
1989 & LBS identifiers \cite{Oksanen.2021} & Identifiers reduced to minimum requirements. & Typed lists per implement class strongly simplified.\\
\addlinespace[1pt]
1993 & LBS data dictionary \cite{Robra.1993} & Open dictionary, supplements by any expert at any time. & Content freedom by design, for maintainability.\\
\addlinespace[1pt]
1993 & First LBS plugfest \cite{Oksanen.2026b} & Fertilizer spreaders of four manufacturers connected. & Multi-brand plug-and-play shown for distribution implements.\\
\addlinespace[1pt]
1994 & LBS pilot project \cite{Schloesser.1994} & Task and FMIS data transfer left least defined. & Gaps could not be tested.\\
\addlinespace[1pt]
1995 & First working draft of ISO 11783-10 \cite{Hofstee.1999} & Task controller application layer drafted. & Start of the ISO task controller specification.\\
\addlinespace[1pt]
1997 & LBS at 125 kbaud \cite{Oksanen.2021} & Same rate as the ISO draft, so that both systems can share one bus. & ISO moved to 250 kbaud; the bridge was not used.\\
\addlinespace[1pt]
1999 & ISO working draft of Part 11 & Dictionary typed per implement class (16 classes of 16 by 16 entries). & Namespaces only, nothing mandatory per class.\\
\addlinespace[1pt]
2000 & LBS+ \cite{Spangler.2001c} & Two incompatible dialects merged; the terminal controls all user interaction and the implement exchanges only process data; proprietary farm-computer formats instead of the ADIS-based task data of DIN 9684. & The standardized task data exchange is bypassed before ISO adoption.\\
\addlinespace[1pt]
2002 & Flat dictionary & Implement type removed from the identifier. & Typing of process data lost.\\
\addlinespace[1pt]
2003 & XML task data & XML interface; DDE defined as identifier plus definition. & Flat, request-driven dictionary.\\
\addlinespace[1pt]
2005 & Generic device description & No difference between implement, sensor system and tractor; optional hierarchy. & Structure freedom.\\
\addlinespace[1pt]
2006 & First ISO 11783 task controllers on the market \cite{Stone.2008} & Products built on a TC specification that was still changing in 2003 \cite{Miettinen.2006}. & Field use of the generic device description begins.\\
\addlinespace[1pt]
2010 & AEF functionalities \cite{Oksanen.2021} & Implementation Levels replaced by functionalities and generations; TC-BAS, TC-GEO and TC-SC named as subtypes of the TC. & Capabilities shown to farmers, not an implement information model; automated conformance tests came later.\\
\addlinespace[1pt]
2015 & ISO 11783-10, second edition \cite{ISO11783-10} & Annex F example pools; version 4. & Specification by example; version 4 not adopted.\\
\addlinespace[1pt]
2016 to 2026 & No further milestone (``TC winter'') & No new edition of ISO 11783-10; TC work moved to AEF project teams (Section~\ref{sec:3.5}). & The market still runs version 3.\\
\bottomrule
\end{tabular}
\end{table*}
\subsection{A second edition built by the original architects (2010 to 2015)}
\label{sec:3.4}
Industry certification has occurred since 2010 based on functionalities, such as TC-BAS, TC-GEO and TC-SC, rather than by information models of implements~\cite{Oksanen.2021}. In the same period, work on the second edition of ISO 11783-10 took place, and the edition of 2015 moved the TC from version 3 to version 4~\cite{ISO11783-10}. Version 4 introduced quality improvements and additional features, for example peer control and data logging, along with several implementation notes~\cite{ISO11783-10}. In addition, the certified functionalities TC-BAS, TC-GEO and TC-SC entered the standard itself as capabilities, which the TC and the client report in the version message~\cite{ISO11783-10}. The AEF clarifications of Part 10, which were published as exceptions, have been folded into the editions of ISO 11783-10~\cite{ISO11783-10,AEF009}. The DDOP modelling guidance was first only available in an AEF guideline. This guidance moved into the standard as Annex F in 2015, and it was then removed from AEF guidelines. Range checking was improved by two new error codes in the process data acknowledgement~\cite{ISO11783-10}. Finally, the standard introduced the extended structure label for a more detailed identification of the DDOP~\cite{ISO11783-10}.

The project succeeded mainly thanks to the ISO experts who had been the main architects of Parts 10 and 11 from 1999 to 2005, during the first post-LBS Task Controller setup. Version 4 of 2015 was a success as a standard; the improvement over the earlier edition was significant in several details from which the earlier version suffered. Nevertheless, implement typing was not addressed. An attempt towards that was made with Annex F and its examples. However, even though Annex F is formally normative, its substance consists mainly of example pools grouped by functionality, which use placeholder DDIs and recommended items~\cite{ISO11783-10}. Annex F calls its own content guidelines and examples~\cite{ISO11783-10}, which waters down its normative character. In addition, examples and attachments contradict each other in places, and Section~\ref{sec:4.2} gives the details.
\subsection{Transition and growth by request (2016 to 2026)}
\label{sec:3.5}
Along with other standardization preparation of ISO 11783, the TC work moved from ISO/TC 23/SC 19/WG 1 to the AEF projects around 2015. ISO working group experts work as volunteers without a budget of their own, whereas the AEF has more than 200 members and income from licence fees for its conformance test and database~\cite{Olliver.2023}. The organization that receives the delegation of preparatory work for a standard carries the responsibility and the accountability for progress and timely results. After the move, the ISO working group did no further TC work of its own, so the standstill since then is not the fault of the ISO experts. During this transition, the group of experts changed considerably, where some experts retired, one leading architect passed away and some were dropped, while new experts entered mainly from the software developer side of standard implementation. From 2015, TC work in the AEF had no dedicated project and continued at low intensity in a subgroup of a general project team, which prepared a TC 2.0 proposal. However, the subgroup worked mostly on clarifications and conformance tests of the existing TC generation from late 2017, whereas a dedicated TC 2.0 project started only in 2020. After 2017, almost none of the original architects remained available as an expert, a trend that has continued until today, with consequences discussed in Section~\ref{sec:4.3}. 

Version 4 was never adopted in the field, and the market still runs version 3, on which the certified TC generation is based~\cite{Oksanen.2021}. The dictionary continued to grow by request and reached 776 entities in 2026~\cite{ISO11783-11}. Track control (TRACK) was released in 2026~\cite{AEF053}; however, it is not a milestone of task control because it uses the TC protocol for the real-time exchange of guidance track data between the TC and the implement and does not extend the task data model.

The ASABE lecture of 2021 concluded that the TC should have been ``strongly type defined'' with device profiles, as in CANopen or DeviceNet~\cite{Oksanen.2021}. In the same year, the proposal was presented to the AEF members in a TechTalk, which communicated the foundational and architectural problems and featured nine candidate device profiles and test procedures per profile for both the TC server and the TC client~\cite{Oksanen.2021TT}, but the delegated work did not change its course afterwards. Two consequences follow for this paper. First, the design freedom has accumulated for more than 20 years. Second, it is not too late because no new version is established in the market, so a clean next version is still possible. Table~\ref{tab:timeline} summarises the milestones from 1984 to 2026 with the decision taken and its consequence. The ``AI winter'' represents a period of lower investment and expectations, during which research continued but proceeded on a smaller scale. By analogy, the years since 2015 constitute a ``TC winter,'' where the industry invested less architectural capacity in task control standardization while continuing work to produce clarifications and exceptions without achieving a new milestone. The TC winter is organizational as well as technical, where a dedicated TC 2.0 project has existed since 2020, yet the delegated work kept refining details and no new TC generation was released by 2026.

\section{Problem analysis}
\label{sec:4}
\subsection{Structure freedom}
\label{sec:4.1}
ISO 11783-10 rules for the DDOP are mostly syntactic, covering unique object IDs, element numbers, and parent references~\cite{ISO11783-10}. The 2015 edition contains no device type field and no general depth limit for the element tree, and Annex F admits that many different DDOPs can describe one and the same device~\cite{ISO11783-10}. Even Part 10 itself shows the same boom once as a device element and once as a function element~\cite{ISO11783-10,Siponen.2019}. The device element is one class whose type attribute has seven values, namely device, function, bin, section, unit, connector, and navigation reference, where a boom, a valve and a sensor all share the generic type function, so the type alone does not tell a TC which element is the boom~\cite{ISO11783-10}. The dictionary itself admits the gap, where DDE 350 ``Function or Operation Technique'' combines a device function and an operation technique in one entity, and its comment states that the device element types do not suffice to describe more complex devices in a unique way~\cite{ISO11783-11}. Consequently, similar implements end up with vastly different DDOPs~\cite{Siponen.2022}.

Today, implements of the same type from different manufacturers are modelled in several different ways in their DDOPs, for example tree depth from 1 to 3 levels for fertilizer spreaders. The section control boom, which is the element carrying DDI 160, is on the device element in some DDOPs and on a function element in others. Similarly, the rate channel is on the device, on a function, on a sub-function, or on bins wrongly typed as devices. In addition, section counts are 6, 8, 12, 20 or 24, and section element numbers start at 2, 4, 20, 256 or 300. Over the years, one manufacturer moved from a flat tree to a depth-3 tree. One machine produced two DDOPs, which had 12 and 20 sections, because the operator configuration differed, so the structure is not even fixed per machine. Structural validation is not performed in the chain, and TCs therefore carry varying heuristics, where typically ``boom'' is wherever 160 sits and ``rate channel'' is wherever 158 sits.
\begin{table*}[pos=t]
\centering
\caption{Observations from practice, their root causes and the TC-Next mechanism that removes them.}
\label{tab:observations}
\footnotesize
\renewcommand{\arraystretch}{1.12}
\setlength{\tabcolsep}{5pt}
\begin{tabularx}{\textwidth}{@{}r >{\raggedright\arraybackslash}X >{\raggedright\arraybackslash}p{0.25\textwidth} >{\raggedright\arraybackslash}p{0.31\textwidth}@{}}
\toprule
\textbf{\#} & \textbf{Observation} & \textbf{Root cause} & \textbf{TC-Next mechanism}\\
\midrule
1 & A certified TC and a certified implement fail together in the field. & Abstract rules; test cannot see structure or content. & Profile-specific test generated from the profile file.\\
\addlinespace[1.5pt]
2 & Newcomers obtain competitors' products to copy DDOP structures and DDI choices. & Structure and content freedom. & Normative profile template per implement type.\\
\addlinespace[1.5pt]
3 & Implement makers build DDOP variants for the TC brand they detect. & TC heuristics for unexpected variants. & One DDOP per profile; violating DDOPs rejected.\\
\addlinespace[1.5pt]
4 & After a software update the TC sees a new device and loses the coverage map. & Identity bound to the DDOP. & Machine identity = NAME + serial number.\\
\addlinespace[1.5pt]
5 & Coverage painted from the wrong source (DDI 141, 158 or 160). & Meaning by presence. & One coverage source defined per profile.\\
\addlinespace[1.5pt]
6 & Missing latencies treated as zero, giving overlaps or gaps. & Absence tolerated by the test. & Latencies mandatory, explicit, reported by the implement.\\
\addlinespace[1.5pt]
7 & Geometry not read or wrong; connector or GNSS antenna position missing. & Omissions not tested. & Explicit geometry; tractor as TC client with its own profile.\\
\addlinespace[1.5pt]
8 & FMIS cannot recreate the coverage map after the task. & Geometry and latencies missing in task data. & Complete geometry and latencies in every DDOP.\\
\addlinespace[1.5pt]
9 & Some implements report version 4 without any version 4 test. & Version claim without certification. & Version claim = certification.\\
\addlinespace[1.5pt]
10 & NAME identity numbers missing or duplicated. & Identity rules not tested. & Base identity rules checked by the test.\\
\addlinespace[1.5pt]
11 & Extra licences needed for more sections; farmers cannot see why a combination fails. & Hidden capability limits of the TC. & A TC supports all profiles of its layer level.\\
\bottomrule
\end{tabularx}
\end{table*}
\subsection{Content freedom}
\label{sec:4.2}
The ISO 11783-11 dictionary contains 776 DDEs, which include 93 application rate DDIs in 14 physical dimensions and 19 variants of ``Setpoint ... Application Rate''~\cite{ISO11783-11}. However, nothing narrows the choice per implement type, so an implementer may pick any of these variants. In addition, only 33 of 166 families of setpoint, actual, default, minimum and maximum entities are complete. At the same time, no spreader-specific entity exists, so disc speed, throw width and border spreading are missing. In addition, the DDEs are not normalized, which means that setpoint, actual, default, minimum and maximum of each quantity are separate DDEs for every unit~\cite{Goense.2022}. The unit is also part of each DDE instead of a separate attribute~\cite{Goense.2022}. A normalized dictionary would separate stable coding lists from growing identifier lists~\cite{Goense.2022}, whereas Implement profiles take another route and fix the DDIs per element role. In addition, coded values hide their hierarchy, for example in Actual Cultural Practice (DDE 179) which is a flat list of 19 values, where baling, mowing and tedding are kinds of harvesting and slurry application is a kind of fertilizing~\cite{ISO11783-11}.

The semantics also drift: some implementations used DDI 141 ``Work State'' as a settable section command. Therefore, this DDI was later redefined as an actual work state, and a new setpoint entity was added. In another case, DDE 656 (SC Actual Turn On Time) repeats the sentence of DDE 205 (SC Setpoint Turn On Time) that the value must always be settable by the TC, while its own comment says the implement manufacturer provides the value~\cite{ISO11783-11}. Also known is that a DDOP may carry a proprietary setpoint and actual pair in the default logging set and a proprietary counter pair on the section control element. One of these is settable by the TC, which creates a hidden interaction between matching brands that is invisible to other TCs and to the conformance test.

Furthermore, three rules exist for the placement of the prescription control state (DDI 158) across three sources. Part 10 places it at the same level as the setpoint~\cite{ISO11783-10}, while the DDI 158 attachment places it on every element with a setpoint rate or on element 0 only~\cite{ISO11783-11.ATT158}. Finally, the product implement attachment places it on the main device if all operations support prescription~\cite{ISO11783-11.ATT178}. The same attachment shows five different structures for the same single-product implement~\cite{ISO11783-11.ATT178}. In its examples, DDI 141 is put on the sections below the section control state, which is forbidden by Part 10 for section control sections, and DDI 135 (Offset Y) is labelled as ``Z Offset''~\cite{ISO11783-11.ATT178}. As a result, an implementer who copies any one source can be right and still be incompatible.
\subsection{Abstract rules cap the conformance test}
\label{sec:4.3}
No single rule covers all implements, so requirements are written at an abstract, common level. Consequently, the conformance test cannot check any detail that is more precise than these abstract rules. Therefore, divergent realizations all pass the test, which results in implements that are certified but incompatible. In addition, information is lost through the abstraction process of the standard text and silent knowledge of expert groups, and some TC makers therefore act on assumptions that are not in the standard.

Specification by example serves as a second root cause, as Annex F specifies mainly through example pools rather than rules~\cite{ISO11783-10}. As a result, implementers copy the pictures, and TCs parse the data by matching the pictures. Even the test rules are derived from these examples. These rules are too strict where an example shape became a hard check, which forced sections to be contiguous and rejected legitimate layouts until later relaxed. At the same time, the rules are too abstract where the examples are silent regarding implement type, content, and element order. An untested ``shall'' erodes over time: Part 10 requires connector offsets x, y, z even when all are zero~\cite{ISO11783-10}. Nevertheless, omission of zero values became common practice because the test never checked it.

Official texts even define meaning by absence, where a missing item carries information. For example, the DDE 656 comment states that the TC may use 205 for coverage if 656 is absent~\cite{ISO11783-11}. Similarly, the DDI 158 attachment indicates that the presence of 158 means variable rate support~\cite{ISO11783-11.ATT158}. In a related case, some implements reported section control turn-on and turn-off times as 0 or not at all. Therefore, TCs calibrated better values in the field and wrote them back to the implement. In response, Part 10 now demands these times as settable values adjusted in the TC operator interface~\cite{ISO11783-10}. This process is patching around non-conformance instead of enforcing conformance, which erodes the architecture step by step.
\begin{table}[pos=b]
\centering
\caption{Design principles of TC-Next Implement profiles, the problem that each principle removes, and its mechanism.}
\label{tab:principles}
\footnotesize
\renewcommand{\arraystretch}{1.12}
\setlength{\tabcolsep}{3pt}
\begin{tabularx}{\columnwidth}{@{}>{\raggedright\arraybackslash}p{0.27\columnwidth} >{\raggedright\arraybackslash}p{0.3\columnwidth} >{\raggedright\arraybackslash}X@{}}
\toprule
\textbf{Principle} & \textbf{Problem removed} & \textbf{Mechanism}\\
\midrule
Typing & Structure freedom. & One profile per implement type; fixed roles and element numbers.\\
\addlinespace[1.5pt]
Flat composition & Variant trees, inheritance. & Base profile and building blocks; flat list of profiles.\\
\addlinespace[1.5pt]
Deterministic presence & Items that may or may not exist. & Mandatory, conditional, all or none, forbidden; only listed items allowed.\\
\addlinespace[1.5pt]
No meaning by absence & Omitted zeros, implicit defaults. & Every required value explicit.\\
\addlinespace[1.5pt]
New meaning, new DDE & Semantic drift. & Registry; no reinterpretation.\\
\addlinespace[1.5pt]
Typed process data & Unclear who writes a value and when it is sent. & DPD subtypes from existing properties.\\
\addlinespace[1.5pt]
Data ownership & Write-back workarounds. & Implement reports its own properties.\\
\addlinespace[1.5pt]
Known states only & Guessed states. & Explicit \state{Unknown}.\\
\addlinespace[1.5pt]
Normative files & Specification by example. & Machine-readable profile; generated tests.\\
\addlinespace[1.5pt]
Profile maintenance agency & One-off central decisions. & Project teams develop profiles; IPMA subgroups maintain them.\\
\bottomrule
\end{tabularx}
\end{table}
\subsection{Observations from practice}
\label{sec:4.4}
Table~\ref{tab:observations} lists our observations from task forces, industry project teams and plugfests, which are rarely documented in writing. Each row of Table~\ref{tab:observations} contains an observation and a root cause, which is structure freedom, content freedom, missing semantics, or missing test. 

Newcomers must obtain competitors' products to copy DDOP structures, just to make things right and access the silent information. Implement makers may even build TC-specific DDOP variants after they detect the TC brand~\cite{Oksanen.2021TT}.
\subsection{Consequences}
\label{sec:4.5}
The analysis of this chapter covers structure freedom (Section~\ref{sec:4.1}), content freedom (Section~\ref{sec:4.2}), abstract rules and specification by example that cap the conformance test (Section~\ref{sec:4.3}), and the observations from practice in Table~\ref{tab:observations}. Pairwise testing of implement and TC brands grows with N times M, TC software collects special cases for DDOP variants where every new implement is a regression risk, newcomers need competitors' products which creates a higher entry barrier, and farmers pay with downtime, support ping-pong between brands and unusable documentation data. Plug-and-play in all layers requires strict standardization~\cite{Brodie.2023}. Detail fixes cannot converge because every new option, attachment or DDE adds freedom. The problems are architectural, so a conceptual fix is needed, and Section~\ref{sec:5} states its design principles.

\section{Design principles of TC-Next}
\label{sec:5}
\subsection{Typing and structure}
\label{sec:5.1}
Table~\ref{tab:principles} lists each design principle, the problem it removes and its mechanism. This chapter provides the reasons for these principles, whereas Section~\ref{sec:6} specifies the rules.

\textit{Principle: Typing.} One implement type corresponds to one Implement profile, and one DDOP corresponds to one profile. A machine may offer several profiles, but it provides only one at a time, which the operator selects before the task, for example, a seed drill with a mass rate profile and a seed count profile. The profile fixes the element tree, including roles, the parent of each role, element numbers, and multiplicity for the number of sections, while object IDs stay free inside the pool. In addition, other industries reach comparability by giving up structural freedom, using a fixed template with counted repetitions (Section~\ref{sec:2.4}).

\textit{Principle: Flat composition.} Every implement requires one minimal Base profile combined with flat Implement profiles. Shared content comes from building blocks, for example, mounted three-point, speed, and LOG, which ensures that each profile stays flat and readable through composition instead of derivation chains. A hitching variant, such as mounted or trailed, requires a different kinematic building block rather than a new profile. The Base profile stays minimal, as it needs no complete solution for the work of every implement. Designers of LBS named this balance: too many rules strangle development, while too broad rules make a standard worthless~\cite{Speckmann.1999}.
\begin{figure*}[pos=t]
   \centering
   \includegraphics[width=\textwidth]{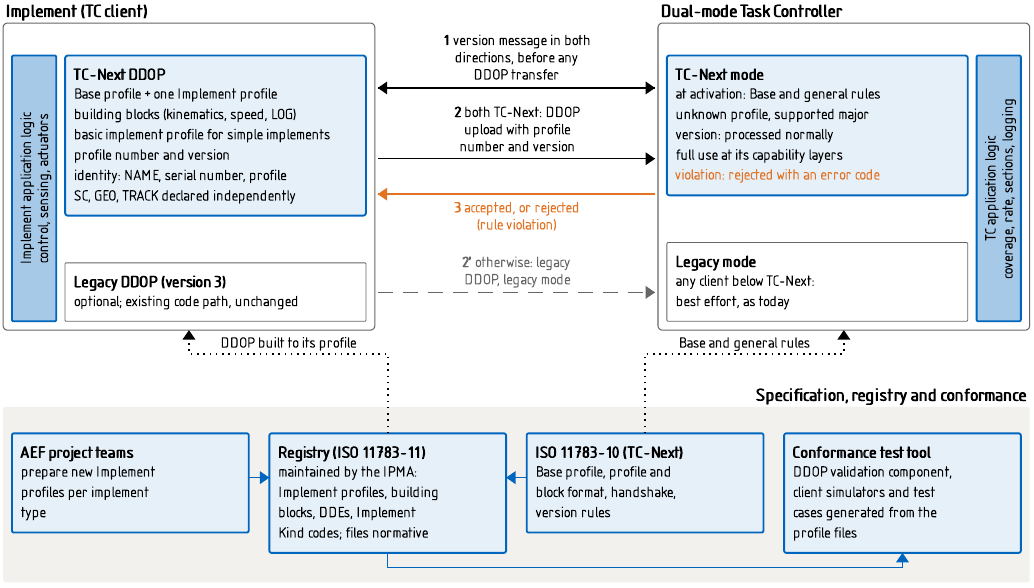}
   \caption{TC-Next architecture: implement and dual-mode TC, each with its own application logic and a TC-Next and a
   legacy adapter, version handshake with checks of the Base and general rules at activation, and the specification,
   registry and conformance test behind it.}
   \label{fig:arch}
\end{figure*}
\subsection{Deterministic presence}
\label{sec:5.2}
\textit{Principle: Deterministic presence.} Four presence terms define every DDI and element role, namely a) mandatory, which is always present, b) conditional, which is present if a declared condition holds and otherwise forbidden, c) all or none, and d) forbidden, which is never present, for example DDI 141. Conditions are declared facts only, such as an installed feature, an offered capability, or the number of sections. Regarding the all or none term, either every element of the role carries the DDI or none does per parent element, for example where every section carries one section X offset if the offsets differ, or none if all sections share the X of their parent. As a result, the TC uses a real if/else instead of an if/maybe, which eliminates any code path for ``maybe present'' and allows the conformance test to check both branches. The term ``optional'' exists only for building blocks, where each Implement profile resolves it to mandatory, conditional, one of a group, or forbidden. An ``optional'' status left in a finished Implement profile is a last resort with a written justification, so the TC works with or without the item and never depends on it. A DDI that the profile does not list for a role fails the test, as only listed DDIs are allowed, although a proprietary range of DDIs 57344 to 65534 is fenced and not forbidden. A proprietary DDI is not settable, is not in the default logging set, has an empty designator, sits on the device element only, serves diagnostics only and never carries process data for the FMIS.

\textit{Principle: No meaning by absence.} No meaning is derived from absence, and no implicit defaults are used by the profile and the implement. Every required value is sent explicitly, even when it is 0 for offsets or latencies. Therefore, a test can tell zero from forgotten. The all or none term does not contradict this principle. All or none is an explicit rule of the profile, for example where sections without an X offset share the X of their parent element, so the shared value is a declared fact and not a default derived from absence.
\begin{table*}[pos=t]
\centering
\caption{Proposed terms and definitions for the behaviour subtypes of device process data (DPD), with the settable property
(S, set by the TC), the proposed task-frozen property (F) and the support of the total trigger ($\Sigma$) required for
each subtype, and illustrative examples.}
\label{tab:dpdsubtypes}
\footnotesize
\renewcommand{\arraystretch}{1.15}
\setlength{\tabcolsep}{5pt}
\begin{tabularx}{\textwidth}{@{}>{\raggedright\arraybackslash}p{0.15\textwidth} >{\raggedright\arraybackslash}p{0.33\textwidth} c c c >{\raggedright\arraybackslash}X@{}}
\toprule
\textbf{Term} & \textbf{Definition} & \textbf{S} & \textbf{F} & $\boldsymbol{\Sigma}$ & \textbf{Examples}\\
\midrule
\textbf{actual value DPD}\newline DPD-AV & device process data whose value is determined by the client and can change at any time & 0 & 0 & 0 & Actual Mass Per Area Application Rate (DDI 7) and the other actual application rates, e.g.\ per volume (DDI 2) or count (DDI 12); Operating State (DDI 905*)\\
\addlinespace[2pt]
\textbf{setpoint DPD}\newline DPD-SP & device process data that carries a target value set by the task controller for the client to apply & 1 & 0 & 0 & Setpoint Mass Per Area Application Rate (DDI 6) and the other setpoint application rates, e.g.\ DDI 1, DDI 11\\
\addlinespace[2pt]
\textbf{control state DPD}\newline DPD-CS & device process data that carries the state of a client function which the task controller switches and the client reports & 1 & 0 & 0 & Prescription, section and track control state (DDI 158, 160, 515), Logging Control State (DDI 903*); all with the same two-bit state\\
\addlinespace[2pt]
\textbf{task-frozen DPD}\newline DPD-F & device process data whose value is determined by the client and remains constant while a task is active & 0 & 1 & 0 & Minimum and Maximum Mass Per Area Application Rate (DDI 9, 10); Maximum Working Width (DDI 70)\\
\addlinespace[2pt]
\textbf{task total DPD}\newline DPD-T & device process data that accumulates a quantity during a task & 1 & 0 & 1 & Total Area (DDI 116)\\
\addlinespace[2pt]
\textbf{lifetime total DPD}\newline DPD-LT & device process data that accumulates a quantity over the lifetime of the device & 0 & 0 & 1 & Lifetime Total Area (DDI 271)\\
\bottomrule
\end{tabularx}
\end{table*}
\subsection{Semantics and ownership of data}
\label{sec:5.3}
\textit{Principle: New meaning, new DDE.} A new meaning requires a new DDE, and TC-Next never reinterprets an existing DDE or attribute. This approach is necessary because TCs and FMIS in the field read existing DDEs the old way. In contrast, the redefinition of DDI 141 in Section~\ref{sec:4.2} serves as a current counter-example. In addition, the meaning of a generic DDI follows from the profile and the element role.

\textit{Principle: Typed process data.} The profile decides per DDI if a value is constant, task-frozen, or dynamic. For example, working width can be dynamic in one profile and task-frozen in another. The subtypes of process data that follow from this are described in Section~\ref{sec:6.2}. Moreover, structural changes of the DDOP occur only between tasks, whereas value changes may happen at any time.

\textit{Principle: Data ownership.} The implement reports its own properties, including its latencies. The TC compensates its own latencies internally, which means that no write-back of TC calibration values into the implement is performed.

\textit{Principle: Known states only.} A state is reported only when known by some means, such as an end switch, a full-stroke sensor, or a fusion of control signals and pressures. Otherwise, the state is \state{Unknown}, and any state may change to \state{Unknown} and back when sensing is lost or regained. In addition, several fields may be packed inside one 32-bit value, for example a state plus its quality. The DDE carries a machine-readable bit layout, so TCs and FMIS decode the data generically as shown in Appendix~\ref{app:newddes}.
\subsection{Testability and governance}
\label{sec:5.4}
\textit{Principle: Normative files.} The machine-readable profile file, for example in JSON, serves as the norm, while text, tables, and figures are derived from it. In contrast, the examples in Annex F of Part 10 act as a source of requirements~\cite{ISO11783-10} (Section~\ref{sec:4.3}), whereas examples here are illustrations generated from the files. This approach follows the same principle as for the DDEs, where the published ISO 11783-11 points to the online database holding the DDE definitions~\cite{ISO11783-11.2007}. Therefore, the same online database can also hold the profile definitions in machine-readable form. Precise requirements lead to precise tests for structure, content, values, and state behaviour per implement type.

\textit{Principle: Profile maintenance agency.} Experts who know the implement type, mainly from its manufacturers, develop a new profile together in a project team. After publication, an Implement Profile Maintenance Agency (IPMA) maintains the profile, where its subgroups each care for a set of related profiles (Section~\ref{sec:6.10}). In addition, this paper proposes the method of profiles, rules and tests, while the spreader profile in Section~\ref{sec:7} is only an example that a project team writes in a final version. If a detail in a profile is wrong, the IPMA subgroup publishes a corrected version, so an error in one detail does not show that the method is wrong.

\section{TC-Next: the proposal}
\label{sec:6}
\subsection{Architecture and version handshake}
\label{sec:6.1}
TC-Next represents the proposed next version of ISO 11783-10, which introduces a clean break. As a consequence of this clean break, backward compatibility is handled per whole implement and per TC, and it is never handled per DDI. Fig.~\ref{fig:arch} shows an implement with a TC-Next DDOP and an optional legacy DDOP, and it also illustrates a dual-mode TC and a specification band that contains Part 10, the profile registry, the Part 11 dictionary, and the conformance test. A version message is exchanged in both directions before the DDOP upload, and both sides enter the TC-Next branch if both support TC-Next, whereas they otherwise enter the legacy branch (\tcn{002} to \tcn{004}, Appendix~\ref{app:norm}). The legacy branch on the implement is allowed, but it is not mandatory. In other words, the legacy branch represents the version 3 era: no rules. 

Accordingly, the TC provides two modes, which are a strict TC-Next mode and a best-effort legacy mode for versions up to 4. Both modes share the same application logic for coverage, rate, and sections, so that the TC maker maintains only one implementation of these functions. In TC-Next mode, the DDOP root carries the profile number and the profile version in a major.minor format. All minor versions of one major version work together in both directions, whereas only a new major version may break compatibility. The TC needs no catalogue of Implement profiles, as it checks the Base profile and the general rules of TC-Next during the activation of a DDOP. These rules include structure limits, DPD subtypes and their bit combinations, forbidden DDIs such as DDI 141 and DDI 57343, and building-block rules and identity. A violating DDOP is therefore rejected with a defined error code, which allows the operator and the service to see the reason. In addition, an unknown profile with a supported major version of TC-Next is processed normally, and the TC uses it at the capability layers that it supports. Full validation against the specific Implement profile is performed by the DDOP validation component of the conformance test in Section~\ref{sec:7.4}, although a TC that knows the profile may also validate in full (\tcn{005} and \tcn{006}).

An implement may report TC-Next only for a certified profile configuration, which means the reported version is a conformance claim and not a wish. In addition, the machine identity consists of the NAME and the serial number, so coverage, history and settings continue across software updates. The structure label changes with every change of the DDOP or of the TC-relevant software, serving only as a cache key for the stored DDOP (\tcn{007} and \tcn{008}).
\subsection{Process data subtypes}
\label{sec:6.2}
Table~\ref{tab:dpdsubtypes} defines six behaviour subtypes of device process data, where the definitions act as rules and the examples only illustrate them. For every DDI, the TC then knows who writes the value, when it may change and whether it is a total, without reading any description text. No new object is needed, as the subtype follows from three properties of the DDOP, namely settable, task-frozen, which is a new property bit, and the total trigger (\tcn{013} to \tcn{017}). Some combinations are invalid, for example settable together with task-frozen, and the TC rejects such a DDOP at activation, while the control source property is not used (\tcn{018}). The member of default set property tells the TC before the task which DDIs may be logged, and the selected logging level decides which of them are logged (\tcn{019}).
\begin{figure}[pos=b]
   \centering
   \includegraphics[width=\columnwidth]{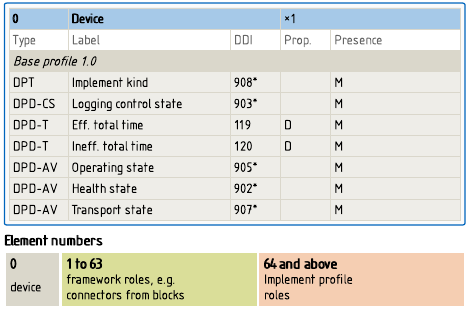}
   \caption{The Base profile: rows of the device element, generated from the machine-readable profile file (DDI
   numbers marked * are illustrative, Appendix~\ref{app:newddes}; D: member of the default set, M: mandatory), and the element number ranges, coloured as the
   origin of the elements.}
   \label{fig:base}
\end{figure}
\subsection{The Base profile}
\label{sec:6.3}
\begin{figure}[pos=b]
   \centering
   \includegraphics[width=\columnwidth]{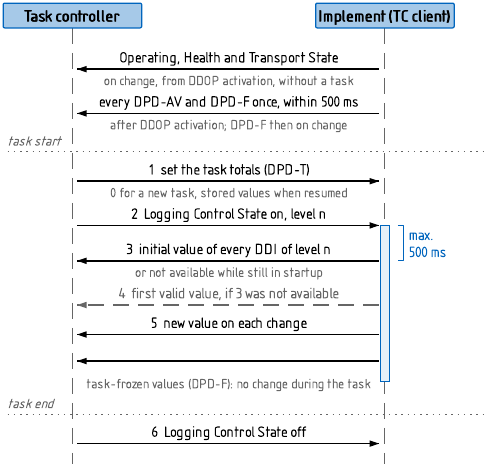}
   \caption{Task start and logging between TC and implement: after DDOP activation, the implement sends every DPD-AV and
   DPD-F once; at task start, the TC sets the task totals before it switches the Logging Control State on; every DDI of the selected level then sends its initial value, or the not-available value
   during startup, within 500 ms, and afterwards on change.}
   \label{fig:sequence}
\end{figure}
The Base profile is minimal and abstract, and every TC-Next implement meets it. However, no device conforms to the Base profile alone, and simple implements without their own controlled functions use the basic implement profile (Section~\ref{sec:6.5}). The Base defines only the device element, without connector or kinematics, as connectors and geometry come from the kinematic building blocks of each Implement profile. Fig.~\ref{fig:base} shows the rows of the device element and the element number ranges. Identity rules require a non-empty, static designator, a serial number, and a non-zero NAME identity number. In addition, the proprietary range is fenced (Section~\ref{sec:5.2}), and DDI 141 and DDI 57343 are forbidden everywhere. The TC switches logging on and off with the Logging Control State and selects the level with it, which replaces Request Default Process Data (DDI 57343) because that DDI cannot stop logging, and the Operating State replaces the Actual Work State, DDI 141 (\tcn{001}, \tcn{009} to \tcn{011}, \tcn{020}).

Part 10 defines the on-change trigger in one sentence, stating that the device can provide the data when its value changes~\cite{ISO11783-10}. In addition, the change threshold counts from the last transmission~\cite{ISO11783-10}. Version 4 of Part 10 added that a client sends the value at the time a measurement starts for every measurement command, although no deadline exists for this first value~\cite{ISO11783-10}. However, the same edition requires generation 1 implementations of TC-BAS, TC-GEO and TC-SC to publish version 3~\cite{ISO11783-10}. As a result, the initial value rule has no effect in the field, and a value that never changes may never be sent. In TC-Next, the initial value is mandatory for every measurement of the selected logging level, regardless of the trigger. This value follows a deadline of 500 ms, which is the same deadline used in the newest TC functionality where the TC sends its values within 500 ms after activation~\cite{AEF053}. Fig.~\ref{fig:sequence} shows the order at task start, where the TC sets the task totals before it switches logging on. Here, an implement still in startup first reports the not-available value, after which values follow on change and task-frozen values (DPD-F) are sent only once. The client sends every DPD-AV and every DPD-F once within 500 ms after the activation of the DDOP, so the TC knows latencies, widths and offsets before the task starts. The TC records these values in the task data at task start, and each Implement profile defines in its logging levels which dynamic DPD-AV are logged during work, such as a moving offset (\tcn{021} to \tcn{024}).
\subsection{Implement profiles}
\label{sec:6.4}
An Implement profile consists of an element tree and one DDI table per element role. Each element role specifies the element type, the parent role, the multiplicity, and the element number or number range. The columns of a role table define the DDI, the object kind as process data or property, the DPD subtype from Section~\ref{sec:6.2}, the property bits, and the triggers. In addition, the table defines presence as mandatory, forbidden, all or none, or conditional with its specific condition. Every implement declares exactly one Implement profile, where simple implements declare the basic implement profile, which is described in Section~\ref{sec:6.5}. Implement profiles form a flat list, which means that no Implement profile inherits from another Implement profile, and shared content comes only from the Base profile and building blocks (Section~\ref{sec:6.6}). For example, a single-rate disc spreader and a twin-rate disc spreader require two separate Implement profiles, where the twin-rate disc spreader profile is not an extension of the single-rate one (\tcn{026} to \tcn{030}).

A conditional row depends on a declared condition, which may be a feature, a capability, or the number of sections. Each Implement profile or profile family defines its own features DDE, using two bits per feature in the ISO 11783 2-bit convention to indicate if a feature is installed but not enabled, for example because its licence is missing, installed and enabled, in error, or not installed. A feature declares installed hardware, for example hopper weighing, which makes the hopper content mandatory. Section control and prescription control are defined inside each Implement profile, as implement types differ in details that cannot be defined globally. An implement may offer both, neither, or only one of these controls. It is commonly known that a TC that assumes every implement offers both fails with machines on the market that offer only one of them. Further capabilities, such as track control, multiply the combinations (\tcn{031} to \tcn{033}).

The profile lists which triggers and DDIs belong to each logging level (\tcn{034}). Maximum update rates per profile limit the bus load, where TC-Next fixes the mechanism and the project team sets the numbers. Fig.~\ref{fig:profile} shows a complete profile, and Appendix~\ref{app:newddes} lists the new DDEs of the example.
\subsection{The basic implement profile and the Implement Kind}
\label{sec:6.5}
A separate Implement profile is created only when the data model or behaviour differs from every existing Implement profile. In addition, many implements have no controlled functions of their own, for example a plough, subsoiler, harrow, or roller. One basic implement profile builds on the Base profile, and the basic implement profile is a real Implement profile, whereas the Base profile is never used alone. This read-only profile carries identity, the Implement Kind, the working width, the Base states, and exactly one kinematic building block, containing no setpoints or commands. The kinematic building block is either mounted three-point or a single axle with a drawbar without steering. For example, a mounted plough and a trailed roller use the same basic implement profile, but they differ in their kinematic building blocks. In addition, this profile is not for transport trailers, which use their own Implement profile with volume, payload, loading and unloading. The Base profile carries the new DDE Implement Kind as a device property on the device element of every implement, with the illustrative DDI 908*. This property is intended mainly for the FMIS, for example machine records, cost accounting and the attribution of tractor data. Its purpose differs from the NAME, which identifies a control function on the network, and the Actual Cultural Practice (DDI 179), which names the operation that an element performs. Its value is the code of the ISO 3339-0 classification~\cite{ISO3339-0} written as a decimal number. For example, the code 03.1.04.2.5 for a roll-over mouldboard plough gives 3104250, and its parent 03.1 for primary tillage equipment gives 3100000, while removing the last level of the code gives the parent kind. ISO 3339-0 remains the backbone of the code list. Newer kinds without a code get codes in free positions under their parent by the same rule (Table~\ref{tab:appD}), such as strip tillage machines with 03.1.11 and value 3111000. As a result, the TC and the FMIS can attribute tractor data, such as hitch draught, working time, and distance, to an identified implement kind. This approach uses the IMI implement indicator from Section~\ref{sec:8.5} as a precursor (\tcn{012}, \tcn{041} and \tcn{042}).
\subsection{Building blocks}
\label{sec:6.6}
A building block represents a group of rows or element roles that recurs across different implement types, which the profile reuses instead of repeating. A block only adds an element, such as a connector, or rows on an existing role of the Base, or both. As a result, a block never weakens the Base or the Implement profile, and the phrase ``uses block X'' always means the same content. A block contains only mandatory rows, whereas an optional part becomes a smaller block of its own. In addition, each Implement profile lists the blocks it permits, which may be mandatory, conditional, or part of a group of which exactly one is present. A block that is not listed by the profile is not allowed (\tcn{035} and \tcn{036}).

This paper gives few examples, as the catalogue of blocks is developed together with all Implement profiles. For example, kinematic blocks form a ``one of'' group, where mounted three-point variants with a front connector with X and Y offsets, connector type, and connecting role contrast with trailed variants using a single axle, internal joint, or steered axles. A conditional block is present as a whole or not at all, for example the LOG block with lifetime totals, which is present only with the LOG capability, the lifetime totals functionality of ISO 11783-10~\cite{ISO11783-10}. The speed block contains speed source and actual speed, and it is mandatory for every implement that uses a travel speed in its own control. The operator may change the speed source during work (\tcn{037} and \tcn{038}).

A twin-rate disc spreader uses three blocks, namely mounted three-point, speed, and LOG, as shown in the complete profile in Fig.~\ref{fig:profile}.
\subsection{Implement states}
\label{sec:6.7}
The implement states serve as an add-on to the profiles, which helps the TC and the FMIS while preparing implements for autonomous operation (Section~\ref{sec:8.2}). Three state DDEs on the device element, namely Operating State, Transport State, and Health State, are sent on change and unsolicited from DDOP activation, independent of a task. In addition, health and motion remain separate DDEs. The Operating State uses one global DDE for all profiles, where the Base uses values 0 to 15 including \state{Unknown}, \state{Not working} and \state{Error}. Implement profiles add values from 16 upward through the registry. Regarding the Transport State, \state{Transport locked} defines the condition that the implement needs for road transport, because only the implement knows what this takes. Machines that do not fold report \state{Transport locked} or \state{Field}. \state{Unknown} may change to any value, and any value to \state{Error}; while the Transport State is not \state{Field}, the Operating State is \state{Not working} on all elements. Each Implement profile defines its further values and transitions per element role, as Fig.~\ref{fig:fsm} shows for a spreader side in Section~\ref{sec:7.3} (\tcn{039} and \tcn{040}).
\subsection{Changes to ISO 11783-10 and ISO 11783-11}
\label{sec:6.8}
\begin{table}[pos=b]
\centering
\caption{Changes proposed for TC-Next in ISO 11783-10, ISO 11783-11, the conformance test and the certification database,
with the section where each change is specified.}
\label{tab:patch}
\scriptsize
\renewcommand{\arraystretch}{1.08}
\setlength{\tabcolsep}{3pt}
\begin{tabularx}{\columnwidth}{@{}>{\raggedright\arraybackslash}X c@{}}
\toprule
\textbf{Change} & \textbf{Sec.}\\
\midrule
\multicolumn{2}{@{}l}{\textbf{ISO 11783-10}}\\
Version message with version 5 (TC-Next); handshake in both directions before the DDOP upload; otherwise the legacy branch. & \ref{sec:6.1}\\
Device object: profile number and profile version (XML attributes; in the binary pool an Extended Device Attributes block that reuses the extended structure label block of version 4). & \ref{sec:6.1}\\
Activation check of the Base profile and the general rules; a violating DDOP is rejected with a defined error code. & \ref{sec:6.1}\\
New DPD property bit task-frozen (e.g.\ the bit with value 32) and the six DPD subtypes of Table~\ref{tab:dpdsubtypes}; control source property not used. & \ref{sec:6.2}\\
Logging Control State with logging level; Request Default Process Data (DDI 57343) and Actual Work State (DDI 141) forbidden. & \ref{sec:6.3}\\
Initial value of every measurement within 500 ms; task totals restored before logging starts. & \ref{sec:6.3}\\
Latencies and section control times reported by the implement, not settable by the TC; no write-back of calibration values. & \ref{sec:5.3}\\
New normative annex with the rules for making Implement profiles; Annex F deleted. & \ref{sec:6.8}\\
\addlinespace[2pt]
\multicolumn{2}{@{}l}{\textbf{ISO 11783-11}}\\
IPMA replaces the DDMA: registry of DDEs, Implement profiles and building blocks with numbers and versions, and of Operating State values. & \ref{sec:6.10}\\
New DDEs only together with a published Implement profile or building block. & \ref{sec:6.10}\\
Registry hygiene: machine-readable bit layout of packed DDEs, clear status, versioning, complete units, deprecation instead of reinterpretation. & \ref{sec:5.3}\\
\addlinespace[2pt]
\multicolumn{2}{@{}l}{\textbf{Conformance test}}\\
Implement: DDOP validation component generated from the profile file. & \ref{sec:7.4}\\
Implement: dynamic protocol, state machine (\state{Unknown}, \state{Error}), negative and robustness, minor version and legacy branch tests. & \ref{sec:6.9}\\
Implement with several Implement profiles: tested in each of them, one profile at a time. & \ref{sec:6.9}\\
TC: reference client simulator per Implement profile, generated from the profile file; positive tests with all correct variants within the limits of the profile (sections, conditional rows, features, block combinations). & \ref{sec:6.9}\\
One strict conformance level per Implement profile; no conformance classes. & \ref{sec:6.9}\\
\addlinespace[2pt]
\multicolumn{2}{@{}l}{\textbf{Certification database}}\\
The product page lists the tested Implement profiles (number and version), the certified capabilities and the declared features. & \ref{sec:6.9}\\
\bottomrule
\end{tabularx}
\end{table}
Table~\ref{tab:patch} lists every proposed change per document, including the section that specifies it. The changes to ISO 11783-10 concern only the version message, the device object, DPD properties, logging, and the check at activation. As a result, the migration is a software change without new hardware. In addition, the dictionary and the registry of profiles move to the IPMA (Section~\ref{sec:6.10}) in ISO 11783-11, where a new DDE arrives together with the profile that uses it (\tcn{046}).

ISO 11783-10 gets a new normative annex ``Implement profiles'', which provides precise rules for making profiles regarding profile file format, element roles, number ranges, and presence terms. This annex also specifies DPD subtypes, building blocks, versioning, and the requirements for the conformance test. The general modelling rules that Annex F gives today only through examples and recommended items~\cite{ISO11783-10} become precise requirements in this annex. Annex F is deleted in the TC-Next edition, and the foreword states that the new annex replaces it. Project teams and IPMA subgroups use the new annex to make profiles, while TC engineers need the new annex and all published Implement profiles. Implement engineers implement one published profile file and need no modelling examples any more. Finally, DDOPs of versions 3 and 4 in the legacy branch keep the 2015 edition with its Annex F as their reference.
\subsection{Changes to the conformance test}
\label{sec:6.9}
The test of the implement checks that its DDOP matches the rules of its Implement profile, using a DDOP validation component generated from the profile file in Section~\ref{sec:7.4}. This component checks structure, content, presence, properties, triggers, and block combinations. In addition, dynamic tests check the behaviour that the Base and the profile require, for example the initial value of every measurement within 500 ms, the order at task start, the states including \state{Unknown} and \state{Error}, minor versions, and the legacy branch. An implement that offers several Implement profiles is tested in each of them, one at a time. For the next profile, the operator switches the implement to the other operating mode in its user interface, for example from mass per area to seed spacing (\tcn{047}).

The test of the TC uses a different kind of test, where each Implement profile becomes a reference client simulator generated from the profile file. The test checks the tolerance of the TC, which must work correctly with every correct simulated implement of every profile. This includes the variations within the limits of the profile, such as the number of sections, conditional rows, features, and building block combinations, which are generated automatically. Implement profiles do not reduce the general requirements, so a TC still has to meet all other rules of ISO 11783-10~\cite{ISO11783-10}, which the existing tests keep checking (\tcn{048}).

Today, the certification database does not show which device description or data a certified implement provides. With TC-Next, the product page lists the tested Implement profiles. In addition, control quality, such as latency tolerances and switching accuracy, remains outside this proposal.
\subsection{Governance}
\label{sec:6.10}
\begin{figure}[pos=b]
   \centering
   \includegraphics[width=\columnwidth]{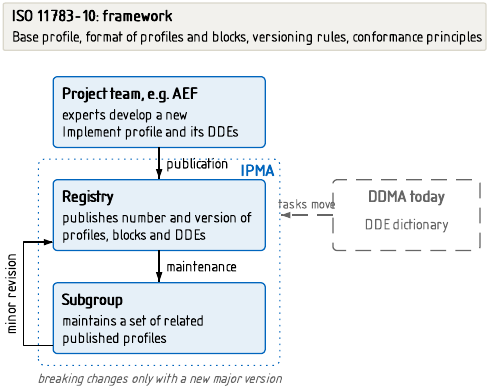}
   \caption{Life cycle of an Implement profile: a project team develops a new profile, the IPMA registry publishes
   it, and an IPMA subgroup maintains it with minor revisions; the tasks of today's DDMA move into the IPMA.}
   \label{fig:lifecycle}
\end{figure}
ISO maintains the framework in Part 10, which includes the Base profile, the format of profiles and building blocks, versioning rules, and conformance principles. Today, VDMA is appointed by the ISO Technical Management Board as maintenance agency of the online dictionary~\cite{ISO11783-11.2007}, known as the ISO 11783 Data Dictionary Maintenance Agency (DDMA). In addition, its maintenance group decides DDE requests one by one, without implement context. The authors propose to establish an Implement Profile Maintenance Agency (IPMA), which is appointed in the same way. The DDMA becomes obsolete because the IPMA takes over all remaining tasks of the DDMA, including the DDE registry. The IPMA works in subgroups, where each subgroup maintains a set of related published Implement profiles and their building blocks. A new Implement profile is developed outside the IPMA in a project team, such as an AEF project team with experts from member companies that build this implement type, before an IPMA subgroup maintains it after publication. Within ISO, the text of a standard is the consensus of the experts within a working group~\cite{ISO-IEC.Directives2.2021}. For an Implement profile, these experts come mainly from manufacturers of the implement type, and also from TC makers, test laboratories, and research. Fig.~\ref{fig:lifecycle} summarizes this life cycle of an Implement profile, which spans from the project team to the IPMA subgroup (\tcn{043} and \tcn{044}).

Minor revisions add profiles, blocks, and quality fixes, and these changes are non-breaking in both directions. Breaking changes are only permitted with a major version (\tcn{045}). In addition, legacy sunset is decided by the certification body when it ends certification of legacy implements, not by this paper.

\section{Worked example: twin-rate disc fertilizer spreader}
\label{sec:7}
\subsection{Machine type and profile structure}
\label{sec:7.1}
\begin{figure*}[pos=p]
   \centering
   \includegraphics[width=\textwidth,height=0.86\textheight,keepaspectratio]{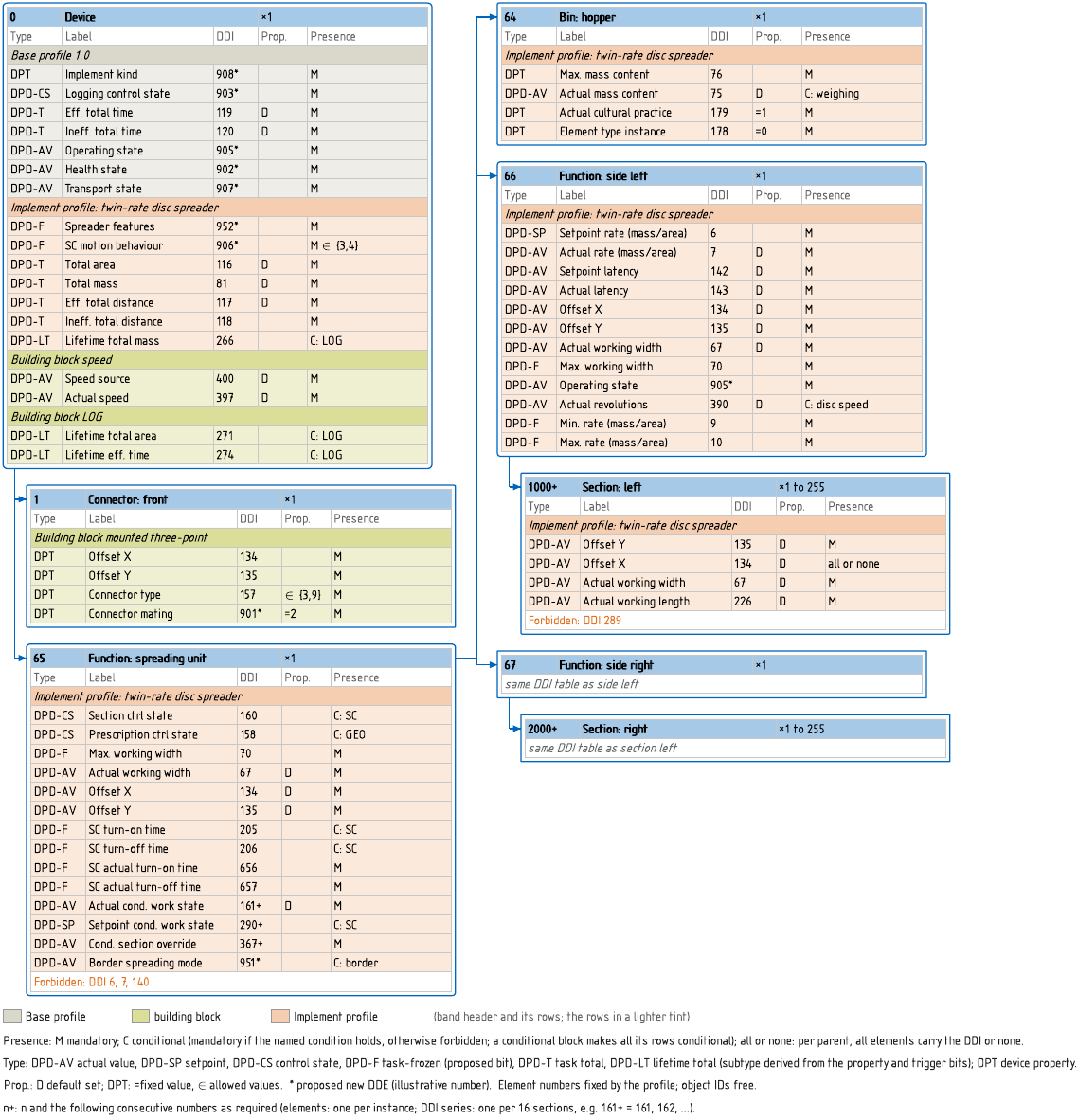}
   \caption{Twin-rate disc spreader profile, generated from the machine-readable profile file: element tree
   with the complete DDI table per element role (DPD subtype or property, label, DDI, properties, presence); the
   colour bands mark the origin of each row (Base profile, building block, Implement profile). The content is
   illustrative, and the project team for the spreader profile sets the final content.}
   \label{fig:profile}
\end{figure*}
The worked example demonstrates every mechanism of Sections~\ref{sec:5} and~\ref{sec:6} once; its content remains illustrative, and the spreader profile project team decides the final content. The machine type is a twin-rate disc spreader, which is a centrifugal spreader for granular fertilizer where the left and right sides are metered independently, and it has its own profile. The fertilizer spreader serves as the example, because the distribution of fertilizer and plant protection products was the first focus of LBS~\cite{Schloesser.1994} and an early task controller application in LBS ran on a fertilizer spreader~\cite{Auernhammer.1996}. Fertilizer spreaders also carried early research and prototypes, such as dynamic weighing for automatic calibration and logging of the applied amount~\cite{vanBergeijk.2001}, and an early task controller prototype that included a fertilizer spreader~\cite{Miettinen.2006}. The tree in Fig.~\ref{fig:profile} shows the device as element 0, which leads to the front connector as element 1 and the spreading unit as element 65. The spreading unit leads to the hopper as element 64, the left side as element 66, and the right side as element 67. Each side leads to its sections, where left sections start from element number 1000 and right sections start from element number 2000. However, some TCs in practice derive the order of the sections from their Y offsets. Part 10 gives offsets precedence over element numbering for location-based control~\cite{ISO11783-10}. Therefore, the profile makes both orders agree (\tcn{049} and \tcn{050}).

A spreader without section control, which has no virtual sections, still has one section per side, namely the disc itself. No other limit exists per side, and the only limit is the capacity of the condensed work state DDEs, which cover 16 sections each, totaling 256 sections. The on and off state of each disc is reported in the condensed work state, and at least 2 bits are required on every twin-rate spreader (\tcn{051} to \tcn{054}).

The building block ``mounted three-point'' adds the front connector with X and Y offsets and the connecting role, where the connector type is either three-point hitch mounted or chassis mounted on a self-propelled vehicle. Trailed variants of the spreader use other kinematic blocks, and their kinematic modelling is proposed in earlier work~\cite{Oksanen.2015b,Moll.2025,Moll.2026} and kept separate from the Implement profile concept. Section control state is present only with SC, and prescription control state only with GEO, and the two are independent of each other.

Many DDEs are generic, and the profile gives them a standardized meaning, not the designator. For example, Actual Revolutions Per Time (DDI 390) is a generic rotational speed, but in this profile it represents the disc speed of one side. A second example is Setpoint Mass Per Area Application Rate (DDI 6), which equals the fertilizer rate on a fertilizer spreader side. The same DDI equals the seed rate on a seed drill channel or the manure rate on a manure spreader, among other examples. Therefore, the meaning of a DDI follows from the profile and the element role. Features declare installed hardware, such as weighing, a border spreading device, and a disc speed sensor. For example, DDI 390 is present only with a disc speed sensor, and hopper content is present only with weighing. Fig.~\ref{fig:profile} lists all rows of every element role, including presence, type, and properties.
\subsection{How the profile resolves today's ambiguities}
\label{sec:7.2}
The profile resolves the ambiguities of Section~\ref{sec:4} through strict implementation rules. First, one prescription control state on the spreading unit gates both sides for rate control~\cite{ISO11783-10}. Side setpoints are active only while this state is on, and both side setpoints reset at disable or task stop. This follows the sub-boom pattern of Part 10 with one prescription control state above the rate halves~\cite{ISO11783-10}, which means three sources and three rules from Section~\ref{sec:4.2} become one rule. Aggregate setpoints, actual rates, and percentage rates on the spreading unit are forbidden, because the two side channels define the type, and mass per area is the only rate unit. Second, DDI 141 is forbidden for the work state. Instead, condensed actual work states for all sections of both sides are used on the spreading unit, where bits follow the left-to-right order and the same order as element numbers. Consequently, coverage is painted from these condensed actual work states.

Third, latencies are dynamic per side and are reported by the implement. Section control turn-on and turn-off times are reported by the implement and are read-only, which is a deliberate deviation from Part 10, where these values are settable by the TC~\cite{ISO11783-10} (\tcn{025}). Fourth, side offsets are defined as the mean landing point of the side's granules and are dynamic. The connector offsets X and Y of the mounted spreader are given explicitly, even when they are 0, and section X offset is all or none per side. Fifth, the motion behaviour of section control allows only the values ``on only in forward'' or ``on only in reverse'', so spreading at standstill is never allowed. Within this subset, the manufacturer fixes one value or lets the operator choose before the task.

Minimum and maximum rates serve as physical limits for display and plausibility only; therefore, setpoints must not be clipped with these limits by the TC. Instead, the implement applies what it can and reports the actual rate. Finally, proprietary process data and settable counters seen in today's DDOPs are rejected.
\subsection{Operating states of a spreading side}
\label{sec:7.3}
\begin{figure}[pos=b]
   \centering
   \includegraphics[width=0.85\columnwidth]{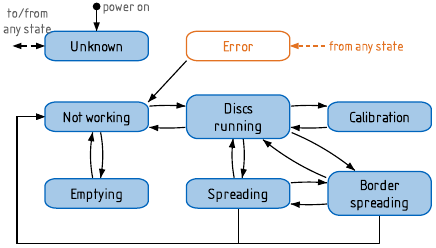}
   \caption{Operating State of a spreading side: profile-defined values and transitions; the Base rules (\state{Unknown} to and from
   any state, any state to \state{Error}) are shown in condensed form.}
   \label{fig:fsm}
\end{figure}
Each side reports its own Operating State, where Fig.~\ref{fig:fsm} shows the values and transitions. The spreader profile family adds \state{Discs running}, \state{Spreading}, \state{Border spreading}, \state{Calibration}, and \state{Emptying} to the Base values \state{Unknown}, \state{Not working}, and \state{Error}. A typical path follows \state{Not working}, \state{Discs running}, \state{Spreading}, \state{Border spreading}, and then back to \state{Discs running} and \state{Not working}. \state{Discs running} comes from a disc rotation sensor or from sensor fusion, and the side reports \state{Unknown} without sensing. At device level, the combined state is \state{Error} if a side is in \state{Error}, otherwise the higher side state is used in the order \state{Border spreading}, \state{Spreading}, \state{Emptying}, \state{Calibration}, \state{Discs running}, \state{Not working} and \state{Unknown}. Effective distance and time are counted while at least one side is \state{Spreading} or \state{Border spreading}.
\subsection{DDOP validation in the conformance test}
\label{sec:7.4}
The existing conformance test tool tests TC servers and TC clients, and TC-Next adds a DDOP validation component to it. The component accepts every DDOP that follows the spreader profile, which applies to every combination of capabilities and features and any number of sections per side, including more than 16. It rejects, for example, a connector Offset Z, a wrong connector type, or a capability that is declared while its control state is missing. The component rejects section control rows when only prescription control is declared, a condensed work state series with too few or too many members, a side without a section element, and Request Default Process Data (DDI 57343) (\tcn{047}).

The public Annex F rules~\cite{ISO11783-10} accept different topologies of the same machine type as equally valid, as shown in Section~\ref{sec:4.1}, whereas the profile admits exactly one structure. When applied to a legacy DDOP, the component reports errors, for example no mapping to the profile roles, missing Base items, DDIs not listed for the role, DDI 141, and proprietary process data. Migration of a legacy DDOP with the same topology as the profile requires renumbering, moving totals, and using the Operating State instead of DDI 141. In addition, migration involves removing aggregate setpoints and proprietary process data, adding the Base items, and performing a software change without new hardware. These are static checks only, as runtime behaviour and state machines need the dynamic tests of Section~\ref{sec:6.9}.
\subsection{Beyond the spreader: the profile catalogue}
\label{sec:7.5}
In this paper, we extend the ASABE proposal with the catalogue in Appendix~\ref{app:catalogue}, which groups families by NAME device class. For example, tractors form their own category, which includes front-steered, articulated, and tracked variants, plus an autonomous carrier. The tractor becomes a TC client with its own Implement profile, which closes the geometry chain from GNSS antenna to implement. 

In the seeding family, seed drills are divided by rate unit, which is mass or seed count. In contrast, air seeding systems are defined as two coupled machines consisting of cart and tool, where product supply occurs across the machine boundary. Similarly, the fertilizer family contains single-rate disc, twin-rate disc, pneumatic boom, and liquid applicator. Sprayers and harvesters are listed, where harvesters consist of vehicle body plus processor, and headers are defined as separate Implement profiles. Coupled machines with two DDOPs, such as an air cart and its seeding tool or a combine and its header, need a link across the two DDOPs which TC-Next does not yet define, and this relates to the topology item of Section~\ref{sec:8.6}. Finally, multi-component implements, such as combination cultivators, get their own profile. 

Due to limited resources, only the twin-rate spreader is worked out in full in this paper. Nevertheless, the catalogue in Appendix~\ref{app:catalogue} shows that the Implement profile scheme scales to all implement types.

\section{Discussion}
\label{sec:8}
\subsection{Migration and the cost of change}
\label{sec:8.1}
The Task Controller is one of the most tested functionalities in the AEF conformance test on the server side and on the client side. However, the test covers DDOP structure and content only weakly (Section~\ref{sec:2.3}), and therefore certification has not removed the field issues of Table~\ref{tab:observations}. A critical mass of companies makes TCs and TC clients and now needs to move to TC-Next. The certification database shows whose qualified experts to invite to the project teams.

No new hardware is required for the mandatory content, where a state the machine cannot sense is reported as \state{Unknown}. A likely objection is that version 3 products model implements differently, for example the section control state on another element (Section~\ref{sec:4.1}). This variance is exactly what TC-Next removes, so the objection is no argument against the proposal. Adapting a DDOP is a software change (Section~\ref{sec:7.4}). The goal is not that every implement made since 2005 receives a software update to TC-Next. Such an implement works at least as well as today with a TC-Next TC, because the legacy mode keeps today's adaptations and tweaks working, so functional machines stay functional. An implement whose ECU has no spare memory stays as it is, while an implement with spare resources can be updated, which is a business decision of each manufacturer. TC-Next can be adopted faster than past TC generations, because one rule set exists per implement type and tests, reference DDOPs, and simulators are generated from the profile files from day one. Incentives include autonomy readiness, lower integration and support cost, long product life, open market for newcomers, and market growth when farmers trust mixed fleets. For example, with tested profiles listed in the certification database, a farmer checks before buying whether a planter supports variable seed spacing or a slurry tanker a nitrogen rate.
\subsection{Autonomy}
\label{sec:8.2}
TC-Next considers autonomy partly through the information model, where a traction unit without an operator knows which data an implement reports. A missing item is a declared fact, such as a conditional row or \state{Unknown}, rather than a fault. Operating, Transport and Health State are explicit and tested (Section~\ref{sec:6.7}). Product liability judges defects against the state of the art~\cite{Basu.2020}. Therefore, published and tested profiles could become that reference for implement data. Partly sensed machines stay valid, while an autonomy-ready implement would sense its states, for example folding, and avoid \state{Unknown} during work.

In addition, autonomy needs safe start and stop, as the unintended start of a spreader or auger is a named hazard~\cite{Aby.2024}. It requires behaviour on loss of communication, commands beyond setpoints, and remote supervision. However, the suitability of the TC protocol is questioned, as the ASABE lecture criticised its overloading already in 2021~\cite{Oksanen.2021}. The profiles are not bound to CAN, and autonomous implements need their own architectural work.
\subsection{Lessons for the standardization process}
\label{sec:8.3}
The authors ask retrospectively whether LBS should have defined the tractor, mounted fertilizer spreader, and mounted field sprayer as separate lists. No answer exists for the past, but TC-Next answers this for the future. In addition, standards are always interpreted differently, so plugfests remain. With Implement profiles, the conformance test covers the data model, and plugfest time goes to the user interface, GNSS functions, and behaviour.

Lessons from LBS show that company interests steered technical decisions (Section~\ref{sec:3.1}). Such interests are legitimate, often hidden, and revealed only later, which can steer a standard away from being future-proof. This pattern reappeared later. Safeguards for the profile work include recorded decisions with technical rationale, reviews driven by requirements and the mechanism, and experts from several manufacturers per implement type. Moreover, the process requires public review of drafts and a neutral agency for maintenance (Section~\ref{sec:6.10}). A lead architect for the framework and each profile family, with a background in system-level information modelling, for example doctoral research, keeps continuity. This architect rejects change requests that only legalize non-conforming products, so products conform to the standard and not the reverse (Section~\ref{sec:4.3}). Continuity does not depend on a single person, as an architecture board in the IPMA and machine-checkable rules in the new annex of ISO 11783-10 keep it when experts change. These safeguards protect small and medium-sized machinery companies and make large and small brands interoperate. This reflects a founding principle of LBS in 1987, when such makers saw their dependence on a few dominant electronics suppliers.

Even a basic term such as boom has no single definition in ISO 11783-10, where the section control boom carries the section control state (DDI 160)~\cite{ISO11783-10}. A boom for prescription carries the prescription control state (DDI 158), whereas sub-booms add one more level, and a combine header without controllable elements is a read-only boom that only reports working width and yield for mapping~\cite{ISO11783-10}. The problem is foundational if such a term cannot be defined in one sentence or one paragraph without exceptions, and wider interoperability cannot come from adding more rules. Implement profiles define the boom per profile as an element role, and a global abstract definition would be convenient for the TC server, but it is not needed. Bottom-up fixes, where implementers from each company bring their own solution, tweak or hack, cannot converge on a foundational problem (Section~\ref{sec:4.5}). The organization that carries the delegated work therefore needs leadership that takes the time to understand the problem and to set a strategy, and does not wait for detail fixes from its experts. Such a strategy would include a decision to stop the fine-tuning and to restart or refactor the work on a new foundation.
\begin{table*}[pos=t]
\centering
\caption{Earlier identified problems, earlier proposals and their relation to Implement profiles.}
\label{tab:earlier}
\small
\renewcommand{\arraystretch}{1.25}
\setlength{\tabcolsep}{6pt}
\begin{tabular}{@{}>{\raggedright\arraybackslash}p{0.19\textwidth} >{\raggedright\arraybackslash}p{0.27\textwidth} >{\raggedright\arraybackslash}p{0.17\textwidth} >{\raggedright\arraybackslash}p{0.29\textwidth}@{}}
\toprule
\textbf{Problem} & \textbf{Earlier proposal} & \textbf{Source} & \textbf{Relation to Implement profiles}\\
\midrule
Loose modelling: similar implements end up with different DDOPs. & Strict modelling rules per element type and a dedicated element type for booms. & Siponen 2019~\cite{Siponen.2019}; Siponen et al.\ 2022~\cite{Siponen.2022} & Direct precursor. The boom element type remains a valid proposal.\\
\addlinespace[3pt]
Bins and booms coupled many-to-many or changed at runtime. & Resource connector between a resource user and a resource, with rate control per pair. & Siponen 2019~\cite{Siponen.2019}; Siponen et al.\ 2022~\cite{Siponen.2022} & Not expressible in a tree. To be addressed together with the profiles, mainly for sprayers and multi-tank seeders.\\
\addlinespace[3pt]
Dictionary growth by request. & Data containers with definition, role and unit instead of one identifier. & Siponen 2019~\cite{Siponen.2019}; Siponen et al.\ 2022~\cite{Siponen.2022} & Alternative route to content freedom. Implement profiles fix the DDIs per element role instead.\\
\addlinespace[3pt]
Section control and other automation functions mixed into the TC protocol. & TC only as the exchange between FMIS and mobile system; section control and implement steering as separate functions. & Oksanen and Auernhammer 2021~\cite{Oksanen.2021} & Track control, added since, is accepted as the last capability inside the TC protocol. New functions need a separate protocol.\\
\addlinespace[3pt]
Implements without a job computer stay outside the data chain. & IMI implement indicator: an electronic type card on the implement (manufacturer, type, year, working width). & Auernhammer et al.\ 2002~\cite{Auernhammer.2002}; patent~\cite{Auernhammer.2003pat} & Precursor of the basic implement profile and the Implement Kind.\\
\addlinespace[3pt]
Low TC data rate on CAN. & Dual stack with a faster parallel transport (ISO FastLane). & Oksanen 2026~\cite{Oksanen.2026} & Faster transport. The information model stays unchanged.\\
\addlinespace[3pt]
Backbone and middleware beyond CAN. & OPC UA, DDS and High Speed ISOBUS. & Siponen et al.\ 2022~\cite{Siponen.2022}; Brodie et al.\ 2026~\cite{Brodie.2026}; Oksanen 2026~\cite{Oksanen.2026b} & Transport and middleware. Implement profiles apply on any transport.\\
\addlinespace[3pt]
Kinematics of trailed implements. & Implement guidance model. & Oksanen and Backman 2015~\cite{Oksanen.2015b}; Moll and Oksanen 2025, 2026~\cite{Moll.2025,Moll.2026} & Kept separate. Kinematic building blocks refer to it.\\
\bottomrule
\end{tabular}
\end{table*}
\subsection{Limits of the example and open topics}
\label{sec:8.4}
The spreader profile is a well-founded draft for the project team, not a finished norm, and unsure elements are left out. Open topics include border and boundary spreading, where company solutions differ for mode, side and type, and the example keeps a minimal draft. In addition, per-section timing is open, as inner and outer sections land at different distances and boom-level times do not suffice. Latencies of boundary spreading systems are dynamic and change during a task, whereas per-section X offsets of a curved spread fan are solved by the all or none rule. Connector Offset Z (DDI 136) is an industry question, as it is interoperable only if all use it the same way. Options are mandatory and explicit even when 0, or deprecated. ISO 11783-10 Annex A asks for X, Y and Z~\cite{ISO11783-10}, but the example keeps X and Y, as few manufacturers use Z on implement connectors. Other Z offsets and own motion sensing are left to further building blocks. The profile mechanism was checked against the structural variety of real DDOPs observed in Section~\ref{sec:4.1}, while a systematic test against a larger corpus of field DDOPs remains future work, as such samples are confidential.

Other Implement profiles (Appendix~\ref{app:catalogue}) are defined by their project teams. It remains open whether element roles such as the SC boom or capabilities such as GEO are shared by all profiles, and whether building blocks pay off across profiles. The speed block serves all profiles that use a travel speed. For sprayers, partial folding while working is open, using the Transport State \state{Field} with reduced width or a sprayer-specific value of the Operating State. Track control (TRACK) stays independently certified and lives in the profiles as a conditional building block. With profiles, its certification is easy and its test can join the TC-Next test.
\subsection{Earlier problems and proposals}
\label{sec:8.5}
Table~\ref{tab:earlier} lists earlier problems, the proposals made, and their relation to Implement profiles. Implements without a job computer, for example ploughs and cultivators, stayed outside the data chain. Auernhammer et al. proposed the IMI implement indicator, which is an electronic type card with manufacturer, type, year, and working width~\cite{Auernhammer.2002}. Draught, speed, and working depth gave an approximated soil resistance map with identified three-point tillage implements~\cite{Demmel.2002}. The TC logged the draft force of the hitch control together with the IMI data and GPS; the resulting draft force maps correlated with the clay content of the topsoil (coefficient of determination 0.6) and, combined with soil conductivity maps, showed the layering of the soil~\cite{Rothmund.2003}. In the authors' view, Germany and Europe would have multi-year, area-wide soil resistance maps today if ploughs and cultivators had used this simple LBS supplement. In addition, hitch draught is on the bus today, but the FMIS cannot use it without knowing the implement.
\subsection{Further architectural work}
\label{sec:8.6}
Implement profiles fix the information model, but four other foundational items need architecture work, not tweaks. First, a client connects to one TC at a time, where switching is manual~\cite{ISO11783-10}. A second TC breaks the design, meaning GEO on one TC and SC on another is impossible. This needs a service and topology architecture for ownership of layers, discovery, and selection. Multiple TCs were an open question already in the working group meetings in 2000. Second, process data on CAN carry one 32-bit value per message without timestamps or common time base, so latencies are declared values. Bandwidth does not scale with section counts~\cite{Siponen.2022}. TC updates are limited to about 10 messages per second per signal~\cite{Oksanen.2026,Brodie.2026}. At least one planter manufacturer moved section control to a proprietary system because the TC was too slow. In addition, no encryption or authentication exists~\cite{Oksanen.2026}.

Third, connection, version exchange, pool transfer, activation, task start, stop, pause and timeouts do not form a complete state machine. Functionalities add their own timing rules. LBS already needed message sequences per use case in 2001~\cite{Spangler.2001b}. Fourth, the DDOP gives only basic geometry, such as drawbar length and offsets, but no steering actuators or articulated joints. Combinations such as a seed tank followed by a seed drill cannot be described~\cite{Moll.2026}. A kinematic building-block tree from ECU-provided elements has been proposed~\cite{Moll.2026}. Bringing it into ISO 11783 is future work.

Few experts with an architectural mindset exist in ISO 11783 and the AEF (Section~\ref{sec:3.5}). Therefore, a training programme by standards bodies and universities is proposed. This programme coaches experts from member companies in system architecture, information modelling and standardization method. Trained experts mentor newcomers, so the review of a change no longer rests only on the developers of the affected products.

\section{Conclusion}
\label{sec:9}
RQ1 asks about TC interoperability, which has remained unsolved despite certification because DDOP structure and content are free and the conformance test cannot check them (Sections~\ref{sec:3} and~\ref{sec:4}). The causes are architectural and long-standing, which include an open dictionary chosen for maintainability in 1993, typing removed step by step around 2003, and specification by example in 2015. Therefore, detail fixes cannot converge.

RQ2 is answered by the design principles of Section~\ref{sec:5}, which remove this freedom through typing, with one Implement profile per implement type and flat composition of a Base profile, building blocks and Implement profiles. Deterministic presence is defined with mandatory, conditional, all or none and forbidden; only listed data items are allowed, and every required value is sent explicitly, even when it is 0. In addition, a new meaning needs a new DDE, and machine-readable profile files are the norm, which a maintenance agency keeps.

RQ3 is answered in the affirmative; the twin-rate disc spreader is specified as a complete, machine-readable Implement profile (Sections~\ref{sec:6} and~\ref{sec:7}). Legacy rules accept several structures of this machine, whereas the profile admits exactly one, and the DDOP validation of the conformance test and the reference simulators for testing TCs can be generated from the same file. LBS started task control with a fertilizer spreader, and TC-Next closes the loop with the same machine as its first Implement profile.

For RQ4, ISO 11783-10 needs a version handshake with a legacy branch, the DPD subtypes and a new normative annex for Implement profiles that replaces Annex F. In ISO 11783-11, the dictionary and the registry of profiles are moved to an Implement Profile Maintenance Agency, and the conformance test checks implements against their profiles and TCs with reference simulators (Section~\ref{sec:6}). Typing plus deterministic, testable presence is the decisive change. It should have been done at the foundation, but it is not too late because the market still runs version 3 and the migration is a software update.

The current TC represents a ``wild west'' era, where DDOP structure and content are free and no test checks either, which served the start of the market well. However, it is time to end this era now and move to TC-Next using Implement profiles. ISO should establish the Implement Profile Maintenance Agency (IPMA), which takes over the tasks of today's dictionary agency and maintains the published profiles. Standards bodies and industry should form profile project teams per implement type, starting with fertilizer spreaders, sprayers and seed drills. These project teams need architectural leadership with continuity, rather than relying solely on representatives from various companies. Ending the ``TC winter'' requires a technical solution, of which TC-Next with Implement profiles is likely the largest element next to the four items of Section~\ref{sec:8.6}, and an organizational solution, which is the leadership of the AEF that carries the preparatory work delegated by ISO.

\section*{Declaration of generative AI and AI-assisted technologies in the manuscript preparation process}
During the preparation of this work, the authors used Claude Opus 5.5 (Anthropic) to understand the cited original German texts, to manage the bibliography, to assist with the LaTeX templates, to make text edits, to draft the proposed requirements of Appendix~A in the style of the ISO/IEC Directives, Part~2, to assist in checking the overall consistency of the paper, and to help brainstorm the content envisioned for Appendices~C and~D. After using this tool, the authors reviewed and edited the content as needed and take full responsibility for the content of the published article.

\section*{Acknowledgements}
The authors thank VDMA Landtechnik, the agricultural machinery association of VDMA, for supporting their work since 2019. In addition, the authors thank Daan Goense for his review of the history and for his notes on ISO 11783 Parts 10 and 11, which already sketched mandatory process variables per device class as an early form of device profiles.

\onecolumn
\section*{Appendices}
\appendix
\counterwithin{table}{section}\renewcommand{\thetable}{\Alph{section}.\arabic{table}}
\input{appendixA}
\clearpage
\input{appendixB}
\clearpage
\input{appendixC}
\clearpage
\input{appendixD}

\twocolumn
\bibliographystyle{elsarticle-num}
\bibliography{references}

\end{document}

%% file: appendixA.tex
\section{Proposed requirements as an illustrative draft}
\label{app:norm}
Appendix~\ref{app:norm} collects the proposed requirements of TC-Next in one place in Table~\ref{tab:appNorm}, while the main text gives the reasons and refers to the requirement numbers TCN-001 to TCN-054. The requirements are an illustrative draft which shows how the requirements of TC-Next can be written as short, clear sentences in the style of the ISO/IEC Directives, Part 2~\cite{ISO-IEC.Directives2.2021}. In this style, ``shall'' marks a requirement and ``may'' marks a permission. This is a different manner from today's ISO 11783-10, where many rules are spread over examples, especially in Annex F~\cite{ISO11783-10}. The final wording is not fixed here, and corner cases and the consensus in the standardization work, which ISO has delegated to the AEF, will shape it. The table has seven groups: DDOP and activation, process data and logging, Implement profiles and building blocks, implement states, registry and governance, conformance test, and the twin-rate disc spreader example. The last group applies only to the example profile for the twin-rate disc spreader, and its content is illustrative, as the spreader profile project team sets the final content.

{\footnotesize\renewcommand{\arraystretch}{1.02}\setlength{\tabcolsep}{6pt}
\setlength{\LTcapwidth}{\dimexpr\textwidth-1cm\relax}
\begin{longtable}{@{}l >{\raggedright\arraybackslash}p{0.89\textwidth}@{}}
\caption{Proposed requirements for TC-Next as an illustrative draft in the style of the ISO/IEC Directives, Part 2: short, testable sentences instead of rules spread over examples; the final wording is set by consensus in the standardization work. The requirement numbers TCN-001 to TCN-054 are cited in the text.}\label{tab:appNorm}\\
\toprule
\textbf{No.} & \textbf{Requirement}\\
\midrule
\endfirsthead
\toprule
\textbf{No.} & \textbf{Requirement}\\
\midrule
\endhead
\bottomrule
\endlastfoot
\multicolumn{2}{@{}l}{\textbf{Device descriptor object pool and activation}}\\*[1pt]
\tcnanchor{001} & Each TC-Next device descriptor object pool shall conform to the Base profile and to exactly one Implement profile, which it declares in the device object with its number and version.\\
\tcnanchor{002} & The TC and the client shall exchange the version message in both directions before the upload of the device descriptor object pool, and both shall use the TC-Next branch if, and only if, both support TC-Next; otherwise both shall use the legacy branch.\\
\tcnanchor{003} & A client may keep its existing implementation as a legacy mode next to a TC-Next mode, each with its own device descriptor object pool and protocol behaviour; the version handshake then selects the mode for each connection.\\
\tcnanchor{004} & A TC that supports TC-Next shall also support the legacy branch for clients of versions up to 4.\\
\tcnanchor{005} & At the activation of a TC-Next device descriptor object pool, the TC shall check it against the Base profile and the general rules of TC-Next, and it shall reject a pool that violates them with a defined error code.\\
\tcnanchor{006} & A TC shall accept a device descriptor object pool that declares an Implement profile unknown to the TC if the TC supports the major version of TC-Next, and it shall use the pool at the capability layers that the TC supports; a TC that validates a pool in full against a known Implement profile shall use the highest version that it knows with the same major version, and it shall not reject the pool for rows or building blocks that a higher minor version adds.\\
\tcnanchor{007} & A client shall report TC-Next only for a configuration that is certified for its Implement profile.\\
\tcnanchor{008} & A change of the structure label shall not cause the TC to treat the client as a different machine; the TC shall keep coverage, history and settings bound to the NAME and the serial number.\\
\tcnanchor{009} & The device object shall carry a non-empty designator that does not change, a serial number, and a NAME whose identity number is not zero.\\
\tcnanchor{010} & A TC-Next device descriptor object pool shall not contain the Actual Work State (DDI 141) or the Request Default Process Data object (DDI 57343).\\
\tcnanchor{011} & A DDI of the proprietary range 57344 to 65534 shall be used only on the device element and only for diagnostics; it shall not be settable, shall not be a member of the default set, shall have an empty designator and shall not carry process data for the FMIS, and a TC shall not change its control behaviour based on a proprietary DDI.\\
\tcnanchor{012} & Each TC-Next device descriptor object pool shall carry the Implement Kind as a device property of the device element, with a code that the declared Implement profile lists or a code below one of these in the hierarchy of the Implement Kind code list.\\
\addlinespace[3pt]
\multicolumn{2}{@{}l}{\textbf{Process data and logging}}\\*[1pt]
\tcnanchor{013} & Each device process data object in a TC-Next device descriptor object pool shall belong to exactly one of the subtypes defined in Table~\ref{tab:dpdsubtypes}.\\
\tcnanchor{014} & A DPD-SP, a DPD-CS and a DPD-T shall have the settable property set, and a DPD-AV, a DPD-F and a DPD-LT shall not have the settable property set.\\
\tcnanchor{015} & A DPD-CS shall use a DDE that is defined as a control state in ISO 11783-11, with bits 0 to 1 representing the state as 0 (off), 1 (on), 2 (error) and 3 (not installed), and with further fields starting at bit 2; a control-state DDE shall be used only as a DPD-CS.\\
\tcnanchor{016} & A DPD-F shall have the task-frozen property set and shall support only the on-change trigger, and its value shall not change while a task is active.\\
\tcnanchor{017} & A DPD-T and a DPD-LT shall support the total trigger, and no other subtype shall have the total trigger; the task controller may set the value of a DPD-T when a task is started and shall not set the value of a DPD-LT.\\
\tcnanchor{018} & The settable property shall not be combined with the task-frozen property, the task-frozen property shall not be combined with the total trigger, and the control source property shall not be used.\\
\tcnanchor{019} & The member of default set property shall be set if, and only if, the DDI belongs to at least one logging level of the Implement profile.\\
\tcnanchor{020} & The device element shall carry the Logging Control State with the logging level in bits 2 to 3, coded as 0 (none), 1 (basic), 2 (standard precision) and 3 (high precision).\\
\tcnanchor{021} & After the activation of the device descriptor object pool, the client shall send the current value of every DPD-AV and every DPD-F within 500 ms, independent of a task, and thereafter each DPD-F on change; when the measurement of a device process data object starts, the client shall send its current value within 500 ms, whatever the trigger method; a client that cannot yet provide a value shall send the not-available value of the DDI and shall send the first valid value as soon as it is available.\\
\tcnanchor{022} & With the on-change trigger, the client shall thereafter send the value each time it changes.\\
\tcnanchor{023} & At task start, the TC shall first set the task totals, to 0 for a new task and to the stored values for a resumed task, shall record the current value of every DPD-AV and every DPD-F in the task data, and shall then switch the Logging Control State on with the selected level.\\
\tcnanchor{024} & The measurement of every device process data object of the selected level shall start when the Logging Control State is switched on, and for the objects that a higher level adds, when the level is raised; when the Logging Control State is switched off, these measurements shall stop, and when the level is lowered, the measurements that only the higher level contains shall stop.\\
\tcnanchor{025} & The client shall report its latencies and its section control turn-on and turn-off times, the TC shall not set these values, and the TC shall not write calibration values into the client.\\
\addlinespace[3pt]
\multicolumn{2}{@{}l}{\textbf{Implement profiles and building blocks}}\\*[1pt]
\tcnanchor{026} & An Implement profile shall define, for each element role, the element type, the parent role, the element number or number range, the multiplicity and a DDI table that states the presence, the object kind, the DPD subtype, the property bits and the triggers of each row; element number 0 is the device element, the numbers 1 to 63 are reserved for roles of the Base profile and of building blocks, and the numbers from 64 upward for roles of the Implement profile.\\
\tcnanchor{027} & Each DDI row and each element role of an Implement profile shall have one of the presence terms mandatory, conditional or forbidden; a DDI row may instead have the presence term all or none, with which either every element of the role under the same parent carries the DDI or none does.\\
\tcnanchor{028} & The presence term optional shall be used only for the use of a building block, which each Implement profile resolves to mandatory, conditional, one of a group, or forbidden; as a last resort, a DDI row of an Implement profile may remain optional, with a written justification.\\
\tcnanchor{029} & A mandatory value shall be sent explicitly, also when it is 0, and the TC shall not derive any meaning from the absence of a DDI.\\
\tcnanchor{030} & A DDI that the Implement profile does not list for an element role shall not be present in that role, except a DDI of the proprietary range under the rules of TCN-011.\\
\tcnanchor{031} & A conditional row shall be present if, and only if, its condition holds.\\
\tcnanchor{032} & Each Implement profile or profile family shall define a features DDE with two bits per feature, coded as 0 (installed and not enabled, because a licence, a component or the configuration is missing), 1 (installed and enabled), 2 (error) and 3 (not installed).\\
\tcnanchor{033} & Section control, prescription control and track control shall be declared independently of each other, and a TC shall not infer the presence of one of these capabilities from the presence of another.\\
\tcnanchor{034} & Each Implement profile shall define the content of each logging level, including the DPD-AV whose changes during work the FMIS needs to rebuild the coverage map.\\
\tcnanchor{035} & A building block shall only add element roles or DDI rows, and it shall not modify or remove any row of the Base profile, of the Implement profile or of another building block.\\
\tcnanchor{036} & A building block shall contain only mandatory rows, and an Implement profile shall list each building block that it permits as mandatory, as conditional, or as a member of a group of which exactly one building block is present.\\
\tcnanchor{037} & When a building block is listed as conditional, all of its rows shall be present if the condition holds, and none of them otherwise.\\
\tcnanchor{038} & An implement that uses a travel speed in its own control functions shall include the speed building block.\\
\addlinespace[3pt]
\multicolumn{2}{@{}l}{\textbf{Implement states}}\\*[1pt]
\tcnanchor{039} & The device element shall carry the Operating State, the Transport State and the Health State, and the client shall report each of them when it changes.\\
\tcnanchor{040} & A state shall be reported only when it is known, and as Unknown otherwise.\\
\addlinespace[3pt]
\multicolumn{2}{@{}l}{\textbf{Registry and governance}}\\*[1pt]
\tcnanchor{041} & A new Implement profile shall be registered only for implements whose data model or behaviour differs from that of every registered Implement profile.\\
\tcnanchor{042} & A code of the Implement Kind code list shall not be reused, redefined or deleted.\\
\tcnanchor{043} & The Implement Profile Maintenance Agency shall maintain the registry of the DDEs, the Implement profiles and the building blocks, in which each Implement profile and each building block has a unique number and a version, and each version of an Implement profile names the version of each building block that it permits.\\
\tcnanchor{044} & A new DDE for TC-Next shall be registered only together with the Implement profile or building block that uses it.\\
\tcnanchor{045} & A revision that adds a mandatory row, removes a row, or changes the presence, the object kind, the property bits or the triggers of a row shall increase the major version; any other revision shall increase the minor version.\\
\tcnanchor{046} & A DDE that packs several fields into one value shall carry a machine-readable bit layout in ISO 11783-11.\\
\addlinespace[3pt]
\multicolumn{2}{@{}l}{\textbf{Conformance test}}\\*[1pt]
\tcnanchor{047} & The conformance test tool shall contain a DDOP validation component that is generated from the machine-readable Implement profile and that checks each TC-Next implement DDOP against its Implement profile; an implement that offers several Implement profiles shall be tested in each of them, one at a time.\\
\tcnanchor{048} & The conformance test of a TC shall use, for each Implement profile, a reference client simulator generated from the profile file, and it shall cover the combinations of building blocks and the other variations that the Implement profile permits.\\
\addlinespace[3pt]
\multicolumn{2}{@{}l}{\textbf{Example: twin-rate disc spreader}}\\*[1pt]
\tcnanchor{049} & Sections shall be numbered in ascending order from left to right in the direction of travel.\\
\tcnanchor{050} & The Offset Y (DDI 135) of the sections shall increase with their element numbers.\\
\tcnanchor{051} & Each side of a twin-rate disc spreader shall be represented by at least one element of type section, also when the spreader does not offer section control.\\
\tcnanchor{052} & The total number of sections shall not exceed 256.\\
\tcnanchor{053} & The spreading unit shall report the on and off state of every section of both sides in the Actual Condensed Work State, also when section control is not offered.\\
\tcnanchor{054} & The bits of the condensed state DDEs shall follow the ascending order of the element numbers of the sections, without gaps between the sides.\\
\end{longtable}}

%% file: appendixB.tex
\section{Proposed new DDEs}
\label{app:newddes}
Appendix~\ref{app:newddes} lists new DDEs that the worked example needs for the twin-rate disc spreader profile in Fig.~\ref{fig:profile}. A new DDE is created for every new meaning, and TC-Next never reinterprets an existing DDE because TCs and FMIS read old DDEs the old way. The numbers in Table~\ref{tab:appC} are illustrative only, while the ISO 11783-11 registry assigns final numbers. The Base profile DDEs range from 901 to 950 and the Implement profile DDEs range from 951 to 999. New DDEs are categorized as enumerations with one value per state or as packed values with machine-readable bit fields inside one 32-bit value. The scope column distinguishes between the Base profile for every TC-Next implement and the disc spreader profiles. Operating State uses one global value list, where values 0 to 15 are reserved by the Base profile for \state{Unknown}, \state{Not working}, and \state{Error}. Implement profiles add unique Operating State values from 16 upward, and these values are not used by the Base profile. Feature states are defined by the ISO 11783 2-bit convention, so each feature occupies 2 bits to represent four values: installed not enabled (for example, licence missing), installed and enabled, error, and not installed. These specifications are detailed in Table~\ref{tab:appC}.

{\small\renewcommand{\arraystretch}{1.1}\setlength{\tabcolsep}{6pt}
\setlength{\LTcapwidth}{\dimexpr\textwidth-1cm\relax}
\begin{longtable}{@{}r >{\raggedright\arraybackslash}p{0.2\textwidth} l >{\raggedright\arraybackslash}p{0.16\textwidth} >{\raggedright\arraybackslash}p{0.44\textwidth}@{}}
\caption{Proposed new DDEs of the Base profile, the basic implement profile and the example. Numbers are illustrative (framework 901 to 950, Implement profiles 951 to 999); final numbers are assigned by the ISO 11783-11 registry.}\label{tab:appC}\\
\toprule
\textbf{No.} & \textbf{Name} & \textbf{Type} & \textbf{Scope} & \textbf{Values}\\
\midrule
\endfirsthead
\toprule
\textbf{No.} & \textbf{Name} & \textbf{Type} & \textbf{Scope} & \textbf{Values}\\
\midrule
\endhead
\bottomrule
\endlastfoot
901 & Connector Mating Role & enum & Kinematic and connector building blocks (e.g. mounted three-point) & 0 unknown; 1 provides pulling/pushing power; 2 requires pulling/pushing power; 3 mounted device on host (no traction).\\
\addlinespace[3pt]
902 & Machine Health State & enum & Base & 0 UNKNOWN; 1 OK; 2 WARNING; 3 ERROR.\\
\addlinespace[3pt]
903 & Logging Control State & packed & Base & Bits 0 to 1 state: 0 off, 1 on, 2 error, 3 not installed; bits 2 to 3 level: 0 none (state not on), 1 basic, 2 standard precision, 3 high precision.\\
\addlinespace[3pt]
905 & Operating State & enum & Base & 0 UNKNOWN; 1 NOT\_WORKING; 2 ERROR; 16 DISCS\_RUNNING; 17 SPREADING; 18 BORDER\_SPREADING; 19 CALIBRATION; 20 EMPTYING.\\
\addlinespace[3pt]
906 & Intended Section Control Behaviour in Vehicle Motion & enum & Implement profiles with section control & 0 sections may be on in forward, standstill and reverse; 1 on in forward and standstill, off in reverse; 2 on in reverse and standstill, off in forward; 3 on only in forward (off at standstill and reverse); 4 on only in reverse; 5 on in forward and reverse, off at standstill.\\
\addlinespace[3pt]
907 & Transport State & enum & Base & 0 UNKNOWN; 1 TRANSPORT\_LOCKED; 2 TRANSPORT\_UNLOCKED; 3 UNFOLDING; 4 FIELD; 5 FOLDING; 6 STOPPED\_BETWEEN; 7 ERROR.\\
\addlinespace[3pt]
908 & Implement Kind & code & Base profile (mandatory); each Implement profile lists its allowed kinds & Defined in Appendix~\ref{app:kinds}.\\
\addlinespace[3pt]
951 & Actual Border Spreading Mode & packed & Disc spreader profiles & Bits 0 to 3 side: 0 off, 1 left side, 2 right side, 3 both sides, 4 to 15 reserved; bits 4 to 7 type: 0 not specified, 1 border spreading (to the field edge), 2 boundary spreading (yield-optimised, inside edge), 3 environmental (no product beyond edge), 4 to 15 reserved.\\
\addlinespace[3pt]
952 & Spreader Features & packed & Disc spreader profiles & 2 bits per feature (bits 0 to 1 weighing, bits 2 to 3 border device, bits 4 to 5 disc speed sensor): 0 installed, not enabled (licence/component/configuration missing), 1 installed and enabled, 2 error, 3 not installed (not implemented on this machine).\\
\end{longtable}}

%% file: appendixC.tex
\section{Proposed additions to the Implement Kind code list}
\label{app:kinds}
ISO 3339-0 (from ISO/TC 23) classifies tractors and machinery for agriculture and forestry in a hierarchical code with 11 classes, where its first edition appeared in 1979 and its second and latest edition in 1986, although it is today withdrawn without replacement~\cite{ISO3339-0}. The classification is no longer maintained, but its hierarchy still covers most of today's machines, which are shown below; this paper proposes to leverage it as the backbone of the Implement Kind and to revive it through the additions of the IPMA registry. The NAME device classes of ISO 11783 already follow ISO 3339-0, where classes 1 to 11 run in the class order of ISO 3339-0 (Table~\ref{tab:appDclasses}) from the tractor (01) to transport (09), although irrigation, class 10, is ISO 3339-0 sub-class 05.4 and comes after the harvesters~\cite{ISO11783-11,ISO3339-0}. Two ISO 3339-0 classes were split along their sub-classes, namely soil working into primary and secondary tillage and harvesting into grain, root crop and forage harvesters. The device classes stop at about the sub-class level, and the later classes up to 27, such as forestry machines, municipal work, sensor systems and utility vehicles, do not follow the ISO 3339-0 order. The Implement Kind returns to the full ISO 3339-0 hierarchy, which extends down to the single machine and is encoded by the rule below.

{\footnotesize\renewcommand{\arraystretch}{1.1}\setlength{\tabcolsep}{6pt}
\setlength{\LTcapwidth}{\dimexpr\textwidth-1cm\relax}
\begin{longtable}{@{}r l l >{\raggedright\arraybackslash}p{0.5\textwidth}@{}}
\caption{NAME device classes 1 to 11 of ISO 11783 (names as in the ISO 11783-11 database~\cite{ISO11783-11}) and their counterparts in ISO 3339-0~\cite{ISO3339-0}.}\label{tab:appDclasses}\\
\toprule
\textbf{Class} & \textbf{Device class} & \textbf{Code} & \textbf{ISO 3339-0 term}\\
\midrule
\endfirsthead
\toprule
\textbf{Class} & \textbf{Device class} & \textbf{Code} & \textbf{ISO 3339-0 term}\\
\midrule
\endhead
\bottomrule
\endlastfoot
1 & Tractor & 01.2 & Basic tractors and walking tractors\\
2 & Primary Soil Tillage & 03.1 & Primary tillage equipment\\
3 & Secondary Soil Tillage & 03.2 & Equipment for seed-bed preparation\\
4 & Planters / Seeders & 04 & Equipment for sowing and planting\\
5 & Fertilizer & 05.3 & Equipment for applying mineral fertilizers\\
6 & Sprayers & 06.3 & Equipment for pest, weed and disease control\\
7 & Harvesters & 07.2 & Equipment for harvesting grain and seed crops\\
8 & Root Harvester & 07.3 & Equipment for harvesting root crops, rhizomes, bulbs and corms\\
9 & Forage harvester & 07.1 & Equipment for harvesting forage crops and cutting lawns\\
10 & Irrigation & 05.4 & Irrigation equipment\\
11 & Transport / Trailers & 09.2 & Equipment for transport\\
\end{longtable}}

Appendix~\ref{app:kinds} lists the proposed additions to the Implement Kind code list, which are presented in Table~\ref{tab:appD}. The classification of ISO 3339-0~\cite{ISO3339-0} with its 962 codes serves as the backbone, where the codes are encoded by the rule below for the Implement Kind DDE in Table~\ref{tab:appC}. In addition, a gap analysis compared ISO 3339-0 with 159 machine kinds in use today that matter to TC clients, such as implements, trailers, self-propelled machines, headers, and sensors. The result shows that 107 kinds have an exact code, 28 have an approximate code, and 24 have no code. Therefore, ISO 3339-0 is a usable backbone, since about two thirds of today's kinds have an adequate code and the 1986 tree has free positions at every level for the gaps. The gaps cluster in a few areas, for example headers as separate implements, air seeding systems with separate carts or hoppers, band application of slurry, and non-chemical weeding. The proposal introduces 58 new codes, consisting of 52 kinds and 6 group nodes, where each one is placed in a free position under its parent by the same encoding rule. Furthermore, attributes such as the hitching type never create a new kind. The list is a draft, and the registry finalizes the codes and keeps the provenance of each code.

The values of the Implement Kind are the classification codes of ISO 3339-0~\cite{ISO3339-0}, encoded by the following algorithm. The code CC.S.DD.a.b.c (class 2 digits, sub-class 1 digit, subdivision 2 digits, three further levels 1 digit each) is written as the decimal number CCSDDabc, with 0 for each missing level. Example: 03.1.04.2.5 (roll-over mouldboard plough) = 3104250; its parent 03.1 (primary tillage equipment) = 3100000. Removing the last level of the code gives the parent kind; in the encoded value, the digits of that level become 0. 0 = unknown (legacy mapping only; not allowed in a TC-Next DDOP). Each Implement profile lists the kinds it allows; the value is one of them or a kind below one of them. Additions: kinds without an adequate ISO 3339-0 code get codes in free positions under their parent, encoded by the same rule (Table~\ref{tab:appD}); sub-class 9 remains ``other''. A code is never reused, redefined or deleted. Values from 100000000 upward are reserved for a future extended encoding; no manufacturer-specific values.

\clearpage
{\footnotesize\renewcommand{\arraystretch}{1.0}\setlength{\tabcolsep}{6pt}
\setlength{\LTcapwidth}{\dimexpr\textwidth-1cm\relax}
\begin{longtable}{@{}l r >{\raggedright\arraybackslash}p{0.27\textwidth} @{\hspace{1.4em}}l r >{\raggedright\arraybackslash}p{0.27\textwidth}@{}}
\caption{Proposed additions to the Implement Kind code list for kinds without an adequate code in ISO 3339-0 (code, encoded value, kind); the parent of each code is the code without its last level. All other values are the ISO 3339-0 codes encoded by the same rule.}\label{tab:appD}\\
\toprule
\textbf{Code} & \textbf{Value} & \textbf{Kind} & \textbf{Code} & \textbf{Value} & \textbf{Kind}\\
\midrule
\endfirsthead
\toprule
\textbf{Code} & \textbf{Value} & \textbf{Kind} & \textbf{Code} & \textbf{Value} & \textbf{Kind}\\
\midrule
\endhead
\bottomrule
\endlastfoot
01.2.01.2 & 1201200 & Articulated tracklaying tractors (four tracks) & 05.3.03 & 5303000 & Anhydrous ammonia applicators\\
01.2.06 & 1206000 & Compact and small tractors & 06.3.03.6 & 6303600 & Canopy sprayers for tree, vine and bush crops\\
01.8.01.9 & 1801900 & Implement steering and side-shift frames & 06.3.03.6.1 & 6303610 & Air-blast canopy sprayers\\
01.8.02.7 & 1802700 & Electric power supply units (PTO-driven generators and high-voltage interfaces) & 06.3.03.7 & 6303700 & Selective spot sprayers\\
02.5.08 & 2508000 & Rural road maintenance equipment & 06.3.03.8 & 6303800 & Front-mounted auxiliary sprayer tanks\\
02.5.08.1 & 2508100 & Salt and grit spreaders & 07.1.04.2.1 & 7104210 & Rotary rakes\\
03.1.09.3 & 3109300 & Tine stubble cultivators & 07.1.04.2.2 & 7104220 & Wheel rakes\\
03.1.11 & 3111000 & Strip tillage machines & 07.1.04.2.3 & 7104230 & Belt mergers\\
03.2.01.5 & 3201500 & Compact disc harrows & 07.1.06.6 & 7106600 & Baler-wrapper combinations\\
03.2.01.6 & 3201600 & Vertical tillage harrows & 07.1.09 & 7109000 & Bale wrappers\\
03.2.05.5 & 3205500 & Bed formers & 07.1.10 & 7110000 & Headers for forage harvesters\\
03.2.06.3 & 3206300 & Knife rollers & 07.1.10.1 & 7110100 & Pick-up headers\\
03.2.08 & 3208000 & Stone and clod separators & 07.1.10.2 & 7110200 & Direct-cut headers\\
03.3.01.4 & 3301400 & Laser weeders & 07.1.10.3 & 7110300 & Rotary maize headers\\
03.3.01.5 & 3301500 & Electric weeders & 07.2.05 & 7205000 & Headers for combine harvesters\\
03.3.05.2 & 3305200 & Intra-row weeders with plant recognition & 07.2.05.1 & 7205100 & Cutter bar headers\\
04.1.03.1 & 4103100 & Pneumatic small-seed broadcasters & 07.2.05.2 & 7205200 & Draper headers\\
04.1.06 & 4106000 & No-till direct drills & 07.5.06.3 & 7506300 & Shaker grape harvesters\\
04.1.07 & 4107000 & Air seeding systems (product cart or hopper separate from the seeding tool) & 07.6.01.1.5 & 7601150 & Groundnut digger-inverters\\
04.1.07.1 & 4107100 & Air carts & 07.6.03.3 & 7603300 & Sweet corn harvesters\\
04.1.07.2 & 4107200 & Front-mounted product hoppers & 07.8.05.8 & 7805800 & Timber trailers with loading crane\\
04.1.07.3 & 4107300 & Seeding tools fed from a separate product cart & 07.9.05 & 7905000 & Coffee harvesters\\
04.2.03 & 4203000 & Sugar cane planters & 09.2.03.3 & 9203300 & Tipping trailers\\
04.3.01.3 & 4301300 & Rice transplanters & 09.2.03.4 & 9203400 & Trailers with push-off wall or moving floor\\
05.1.01 & 5101000 & Lime spreaders & 09.2.03.5 & 9203500 & Platform and bale trailers\\
05.2.06 & 5206000 & Band applicators for liquid manure & 09.2.05.1 & 9205100 & Grain carts\\
05.2.06.1 & 5206100 & Trailing hose applicators & 10.5.03 & 10503000 & Mixer feeder wagons\\
05.2.06.2 & 5206200 & Trailing shoe applicators & 11.1.01 & 11101000 & Mobile crop sensors\\
05.2.07 & 5207000 & Umbilical slurry application systems & 11.1.02 & 11102000 & Mobile soil sensors\\
\end{longtable}}

%% file: appendixD.tex
\section{Profile catalogue}
\label{app:catalogue}
Table~\ref{tab:appA} provides a draft catalogue of Implement profiles, which shows that the profile concept covers the whole range of implements beyond spreaders. The families follow the ISO 11783 NAME device classes, although a NAME device class itself is not a profile. A separate profile is created if a different working principle, a different number of rate or control channels, or a different product type or rate unit exists. Hitching type (mounted, semi-mounted, towed) is no reason for a split. Only the twin-rate disc spreader is worked out in full in Fig.~\ref{fig:profile}. All other entries are defined by a one-line definition and topics that the profile project team must settle. These entries are used as a starting point for the project teams, and they are not final decisions.
{\footnotesize\renewcommand{\arraystretch}{1.1}\setlength{\tabcolsep}{6pt}
\setlength{\LTcapwidth}{\dimexpr\textwidth-1cm\relax}
\begin{longtable}{@{}>{\raggedright\arraybackslash}p{0.1\textwidth} >{\raggedright\arraybackslash}p{0.12\textwidth} >{\raggedright\arraybackslash}p{0.12\textwidth} >{\raggedright\arraybackslash}p{0.27\textwidth} >{\raggedright\arraybackslash}p{0.29\textwidth}@{}}
\caption{Draft catalogue of Implement profiles, grouped by ISO 11783 NAME device class. Each subcategory is a separate profile, and the profiles form a flat list without inheritance. The basic implement profile is not tied to a NAME device class: the implement keeps its own class in the NAME, and the Implement Kind gives its kind. Only the twin-rate disc spreader is worked out in full.}\label{tab:appA}\\
\toprule
\textbf{Family (NAME class)} & \textbf{Main type} & \textbf{Subcategory} & \textbf{Definition} & \textbf{Specialities for the working group}\\
\midrule
\endfirsthead
\toprule
\textbf{Family (NAME class)} & \textbf{Main type} & \textbf{Subcategory} & \textbf{Definition} & \textbf{Specialities for the working group}\\
\midrule
\endhead
\bottomrule
\endlastfoot
Any class (basic implement) & Basic implement &  & An implement without own controlled functions, mounted or trailed, e.g. a plough, subsoiler, harrow or roller. & Lets the TC attribute tractor data such as hitch draught, working time and distance to an identified implement kind (precursor: the IMI implement indicator); a separate full profile only when the data model or behaviour differs; not for transport trailers, which use the transport trailer profile (volume, payload, load and unload).\\
\midrule
1, Tractor: towing and carrying machines & Tractor & front-axle steering & A rigid-frame wheeled tractor steered by the front axle; four-wheel steering (4WS) as an optional feature. & Wheelbase and rear-axle position as the kinematic reference; 4WS declared as a feature (2-bit feature state) with the actual rear steering angle as dynamic data when installed.\\
\cmidrule(l){2-5}
 & Tractor & articulated & A tractor with front and rear frames joined by a steering articulation joint. & Articulation joint position on both frames (fixed), actual articulation angle as dynamic data (needed to place rear-hitched implements correctly from the antenna position), front and rear frame lengths.\\
\cmidrule(l){2-5}
 & Tractor & tracked & A tractor on two (or four) tracks, steered by speed difference between the tracks (or by articulated quad tracks, WG decision). & Track gauge and track length (contact patch), turning-centre reference, actual yaw rate or track speeds as dynamic data for kinematic modelling. Half-track tractors (steered front wheels with rear tracks) are assigned by the WG to the front-axle steering tractor (with a feature) or to a separate profile; four-track articulated machines to the articulated or the tracked tractor.\\
\cmidrule(l){2-5}
 & Carrier &  & A driverless or autonomous machine that tows or carries implements (including self-propelled carriers with exchangeable implements). & The content of the applicable tractor kinematic profile; hitching type self-propelled/carrier for integrated implements; reliance on the implements' state machines (working position, folding, health) without polling. A separate profile or a tractor subcategory is a WG decision.\\
\midrule
2, Primary Soil Tillage & Plough &  & A primary tillage implement turning the soil with bodies, including reversible ploughs. & The working-position state machine is essential (in soil, moving up/down, stopped between); reversible flip; dynamic working width; possible use of the track capability for width adjustment.\\
\midrule
3, Secondary Soil Tillage & Cultivator &  & Secondary tillage with tines or discs at a controlled working depth. & Depth control channel with a safe value equal to the current depth; sections optional.\\
\cmidrule(l){2-5}
 & Power harrow &  & PTO-driven tillage with rotating tools. & Rotor speed, depth.\\
\midrule
4, Planters / Seeders & Seed drill & mass rate; count rate & A drill sowing cereals and similar crops in rows at a rate of mass per area or seeds per area. & Tramline capability (wrapped as is) and its coverage semantics, seed depth, thousand-kernel weight for conversion, optional fertilizer unit as a defined optional part.\\
\cmidrule(l){2-5}
 & Precision planter & seed count; seed spacing & Singulates seeds per row at a population (seeds per area) or an in-row spacing. & Singulation quality and population per row (read-only), downforce (one unit variant fixed by the profile), multi-variety planting (open WG topic).\\
\cmidrule(l){2-5}
 & Air seeding system & air cart; seeding tool & A cart with product tanks meters product into an air stream that feeds a separate tillage/seeding tool. & The product-supply link between the cart's bins and the tool's sections, chain connector roles, long air transport delays.\\
\cmidrule(l){2-5}
 & Tuber planter &  & Plants tubers in rows at a spacing or population. & Spacing accuracy, ridge forming state.\\
\midrule
5, Fertilizer & Disc spreader & single-rate & A centrifugal (spinning-disc) spreader for granular fertilizer in which both discs share one rate setpoint. & Landing-point geometry, border spreading mode, section switching by shutter/feed point, standstill behaviour (off at standstill).\\
\cmidrule(l){2-5}
 & Disc spreader & twin-rate (Fig.~\ref{fig:profile}) & A centrifugal spreader for granular fertilizer whose left and right sides are metered independently. & Dynamic landing-point geometry per side, spreader operation state per side, border spreading, disc speed, hopper weighing as a feature.\\
\cmidrule(l){2-5}
 & Pneumatic boom spreader &  & Granular fertilizer is metered centrally and conveyed by air through a boom to outlets at fixed spacing. & Air-system state (fan), outlet blockage monitoring, transport delay in the air ducts as latency.\\
\cmidrule(l){2-5}
 & Liquid fertilizer applicator &  & Applies liquid fertilizer via a boom or injectors. & Density for mass/volume conversion, nutrient-based rate as a possible separate variant.\\
\cmidrule(l){2-5}
 & Lime spreader &  & Spreads lime or similar bulk amendments at high rates (t/ha) with a conveyor-fed spreading device. & Floor/belt conveyor speed, weighing.\\
\midrule
6, Sprayers & Boom sprayer & single-rate; twin-rate & Applies liquid crop protection products through nozzles on a horizontal boom. & Spray pressure, boom height, circulation/rinsing states, drift-reduction information, optional spot-spraying capability with separate "worked" and "applied" coverage, forward-only or bidirectional SC motion behaviour.\\
\cmidrule(l){2-5}
 & Air-blast sprayer &  & Applies crop protection to row crops (trees, vines) with air assistance to the sides. & Three-dimensional section geometry, row-based coverage, fan state.\\
\cmidrule(l){2-5}
 & Spot sprayer &  & Sprays only where a sensor detects targets. & Separation of worked area vs applied area, detection latency, documentation of the applied spots.\\
\midrule
7, Harvesters & Combine harvester &  & A self-propelled machine that threshes and cleans grain crops delivered by a header. & Long latencies (crop transport through the machine, 15 to 20 s), crop type, dry-matter reference, grain tank (bin) and unloading states, navigation reference and motion state, and linking the yield to the header's sections across the two DDOPs.\\
\cmidrule(l){2-5}
 & Header & grain (combine) & A cutting header for cereals and similar crops (cutter bar or draper). & Header width and section geometry (read-only), header height/tilt states, reel/draper speeds, connector to the harvester (front, needs).\\
\cmidrule(l){2-5}
 & Header & corn (combine) & A row-crop header for maize/corn and similar crops on a combine. & Row spacing and count, row units as read-only units, stalk-roll/snapping states.\\
\midrule
8, Root Harvester & Root-crop harvester &  & Lifts and cleans root crops (potatoes, beets). & Cleaning settings, yield per row.\\
\midrule
9, Forage harvester & Mower &  & Cuts grass with one or more mower units. & Behaviour "on in forward and standstill"; whether lifting is controllable or reported only (WG decision).\\
\cmidrule(l){2-5}
 & Rake and tedder & rake; tedder & Moves and spreads cut crop with rotors. & Truly dynamic working width, atomic geometry updates, folding.\\
\cmidrule(l){2-5}
 & Baler & round; square & Forms bales from swaths. & Per-bale documentation (counts, mass, moisture, identifiers), preservative application as a control channel, wrapping.\\
\cmidrule(l){2-5}
 & Bale wrapper &  & Wraps bales in film. & Film consumption, wrap counts.\\
\cmidrule(l){2-5}
 & Forage wagon &  & Picks up, cuts and transports forage. & Load mass, cutting length, filling/unloading states.\\
\cmidrule(l){2-5}
 & Forage harvester &  & A self-propelled machine that chops forage delivered by a header. & Additive rate as a control channel, chop length, latencies, header link.\\
\cmidrule(l){2-5}
 & Header & pickup (forage harvester) & Picks up pre-cut swaths. & Pickup width, worked-area semantics (swath vs field area) defined in the profile.\\
\cmidrule(l){2-5}
 & Header & direct-cut (forage harvester) & Cuts standing forage (grass, whole crop) directly. & Cutting width and sections (read-only), header height.\\
\cmidrule(l){2-5}
 & Header & rotary corn (forage harvester) & A row-independent or row-based maize header for forage harvesters. & Working width, unit geometry, header height.\\
\midrule
10, Irrigation & Irrigation system &  & Irrigates fields with moving spans. & Span geometry, own position source, depth per area.\\
\midrule
11, Transport / Trailers & Transport trailer &  & Transports bulk material, possibly with weighing. & Load/unload states, weighing, chain connector roles (front needs traction, rear may provide).\\
\midrule
17, Sensor System & Sensor system & crop; soil & A measuring device, mounted on a host machine or self-contained. & Footprint and latency, exact value semantics, mounting relative to a host.\\
\midrule
23, Mulchers & Mulcher &  & Cuts and shreds vegetation. & Read-only sections, SC motion behaviour "always on".\\
\midrule
25, Slurry Applicators & Slurry applicator & single pump, volume; single pump, nutrient; twin pump, volume; twin pump, nutrient & Applies liquid manure or slurry via trailing hoses, shoes or injectors. & Online nutrient and dry-matter values, filling and agitation states, umbilical systems without a tank.\\
\cmidrule(l){2-5}
 & Solid manure spreader &  & Spreads solid manure or compost from a box with a floor conveyor and spreading beaters. & Weighing, conveyor speed, spread width.\\
\midrule
26, Feeder / Mixer & Feeder mixer wagon &  & Mixes and distributes feed rations. & Ration components, loading from FMIS recipes.\\
\midrule
27, Weeders & Mechanical weeder &  & Hoes or other non-chemical tools remove weeds between or within rows. & Dynamic geometry (side shift), sense-and-act behaviour similar to spot spraying.\\
\midrule
29, Product / material handling & Front loader &  & Lifts and moves material. & Working position (raised/lowered), weighing events.\\
\end{longtable}}